\documentclass[%
 reprint,
superscriptaddress,
 amsmath,amssymb,
 aps,
prstab,
]{revtex4-2}

\usepackage{graphicx}
\usepackage{dcolumn}
\usepackage{bm}
\usepackage{booktabs}
\usepackage{siunitx}
\usepackage{multirow}
\usepackage{enumitem}

\usepackage{xcolor} 
\usepackage[normalem]{ulem}
\usepackage[hidelinks]{hyperref}

\begin{document}


\title{Mode-zero instability driven by the main cavity with PI feedback in double-rf systems}
\author{Wenshu Liang}
\affiliation{National Synchrotron Radiation Laboratory, University of Science and Technology of China, Hefei, Anhui, 230029, China}
\author{Tianlong He}
\email{htlong@ustc.edu.cn}
\affiliation{National Synchrotron Radiation Laboratory, University of Science and Technology of China, Hefei, Anhui, 230029, China}
\author{Qing Luo}
\email{luoqing@ustc.edu.cn}
\affiliation{School of Nuclear Science and Technology, University of Science and Technology of China, Hefei, Anhui, 230029, China}
\author{Weiwei Li}
\affiliation{National Synchrotron Radiation Laboratory, University of Science and Technology of China, Hefei, Anhui, 230029, China}
\author{Zhenghe Bai}
\affiliation{National Synchrotron Radiation Laboratory, University of Science and Technology of China, Hefei, Anhui, 230029, China}
\author{Guangyao Feng}
\affiliation{National Synchrotron Radiation Laboratory, University of Science and Technology of China, Hefei, Anhui, 230029, China}
\date{\today}

\begin{abstract}
The interplay among the beam, rf cavities, and low-level rf (LLRF) feedback is critical to the longitudinal stability in diffraction-limited storage rings.
In double-rf systems employing passive harmonic cavities (HCs), previous studies have focused primarily on HC-driven beam instabilities, while the influence of the main cavity (MC) and its rf feedback on mode-zero stability remains to be systematically investigated. 
Here, we develop a self-consistent framework for digital in-phase/quadrature (I/Q) proportional--integral (PI) LLRF systems, integrating frequency-domain rigid-bunch and Lebedev analyses with time-domain macroparticle tracking. To ensure consistency across methods, we derive the closed-loop MC impedance directly from the digital feedback model implemented in tracking.
Taking the Hefei Advanced Light Facility storage ring as a case study, we perform two-dimensional PI gain scans to determine the mode-zero stability boundaries for superconducting and normal-conducting MC configurations under different bunch-lengthening conditions. 
The results show that the closed-loop MC impedance alone can drive mode-zero instability, with the two MC configurations differing markedly in both feedback-loop and beam stability.
The superconducting MC remains feedback-stable over a much wider proportional-gain range and shows only weak sensitivity to HC detuning over most of the scanned gain plane. In contrast, the normal-conducting MCs are constrained to a much narrower feedback-stable range and, under strong bunch lengthening, exhibit a localized instability at low integral gain that is driven by dipole--quadrupole mode coupling and sensitive to HC detuning.
These results clarify the influence of MC feedback on mode-zero stability and provide a basis for selecting PI gains that satisfy both beam and feedback-loop stability requirements in double-rf storage rings.
\end{abstract}

\maketitle

\section{Introduction}
\label{sec:introduction}
Double-rf systems are widely employed in modern synchrotron light sources to lengthen electron bunches, thereby mitigating intrabeam scattering and extending the Touschek lifetime~\cite{Nagaoka2014Collective}, while the associated increase in synchrotron frequency spread enhances Landau damping and can further improve beam stability~\cite{Cullinan2024Review}.
In a typical configuration, the main cavity (MC) is driven by an external rf generator and regulated in amplitude and phase by a low-level rf (LLRF) feedback system~\cite{Salom2017DigitalLLRF}, whereas the harmonic cavity (HC) operates passively, with its voltage induced by the circulating beam~\cite{Byrd2000Commissioning}.

For such double-rf systems, previous studies of longitudinal stability have largely focused on instabilities driven by the HC impedance. These include Robinson antidamping~\cite{Tavares2014Equilibrium,Robinson1964}, dipole--quadrupole Robinson mode coupling~\cite{Bosch2001Robinson,Cullinan2020MAXIVStability}, the periodic transient beam loading (PTBL) instability~\cite{Venturini2018Passive,He2022PTBL,He2022Perturbation,Cullinan2024ModeOne,Alves2025Models,Gamelin2025DoubleRF,Xiao2025TripleRF,Xiao2026SSRM}, also referred to as the mode-1 instability, and the $D$-mode Robinson instability associated with the high-$Q$ fundamental-mode impedance of a passive superconducting HC~\cite{He2023DMode,He2024DMode}.
For fourth-generation synchrotron light sources, a key finding is that a lower HC $R/Q$ increases the PTBL threshold current, thereby facilitating the desired bunch lengthening without triggering this instability~\cite{He2022PTBL}. This result has motivated the development of low-$R/Q$ HC designs, including the single-cell superconducting HC for the Hefei Advanced Light Facility (HALF)~\cite{Wei2024HALFHC} and the normal-conducting $\mathrm{TM}_{020}$-mode HC concept developed at KEK~\cite{Yamamoto2018Transient,Yamamoto2023ActiveNC}, which has subsequently been adopted for SOLEIL~II~\cite{Gamelin2026NCHC} and ESRF-EBS~\cite{DEli2021ESRFHC}.

\begin{figure}[htbp]
  \centering
  \includegraphics[width=0.9\columnwidth]{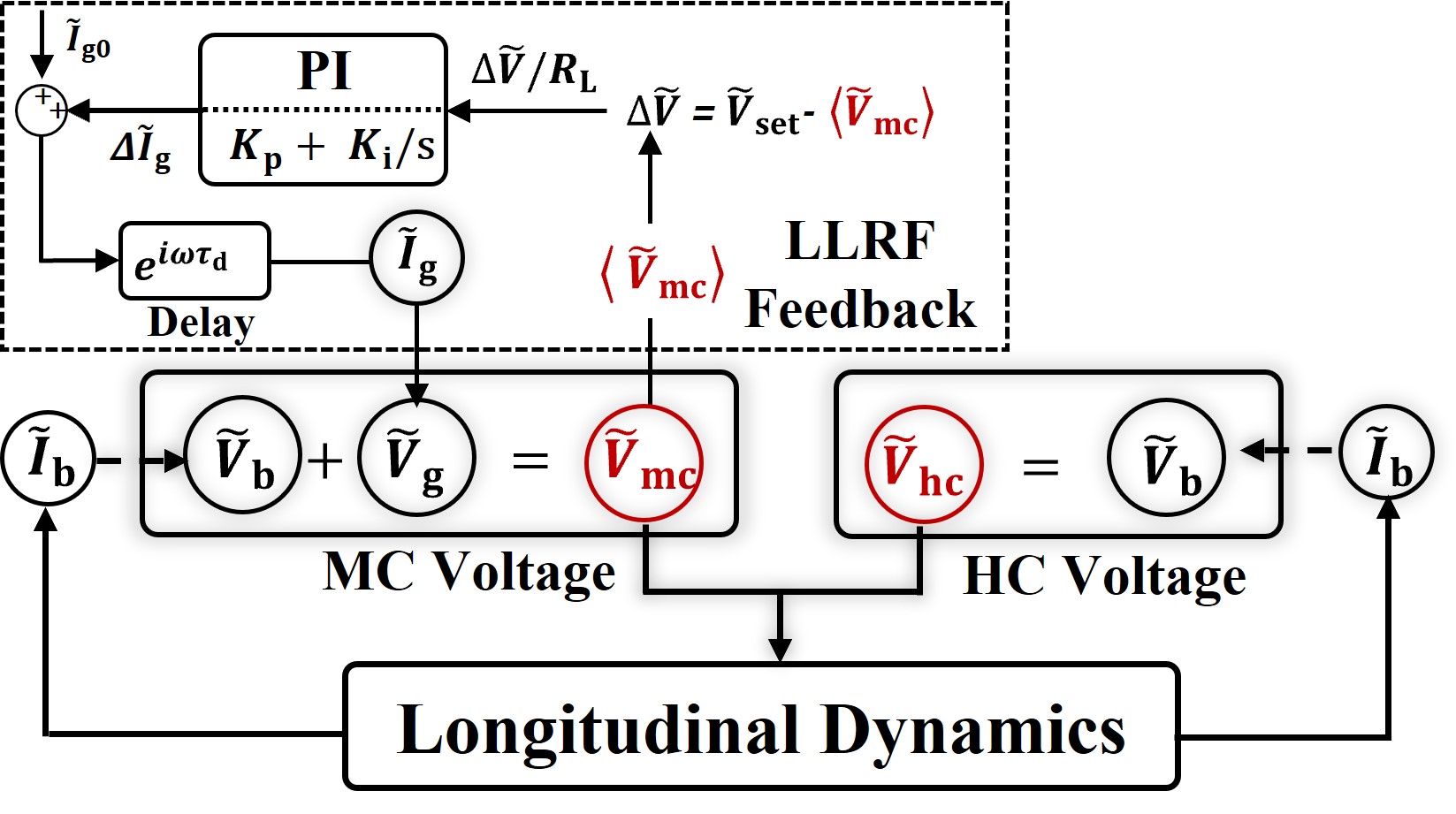}
  \caption{Diagram of the coupled beam--cavity--LLRF
  feedback model for the double-rf systems.
  The MC voltage is regulated by a PI feedback loop.}
  \label{fig:beam-cavity-feedback}
\end{figure}

In most of these analyses, however, the MC is idealized for convenience as a generator-driven cavity that simply supplies the compensating voltage~\cite{Venturini2018Passive}. While this approximation simplifies the problem, it neglects the influence of the MC LLRF feedback. In practice, as illustrated in Fig.~\ref{fig:beam-cavity-feedback}, the MC voltage seen by the beam is the phasor sum of the generator-driven and beam-induced components, with the LLRF loop regulating the generator drive in response to the cavity-voltage error~\cite{Damerau2021RF}. Consequently, the effective MC impedance seen by the beam becomes a closed-loop impedance shaped by the feedback response~\cite{Akai2022Feedback}. Depending on the proportional--integral (PI) gains, loop delay, and residual loop phase~\cite{Shen2025Feedback}, this closed-loop impedance can alter the damping of the mode-zero oscillation and drive a mode-zero instability even when the bare MC and the feedback loop are individually stable. Such feedback-induced dynamics are not captured by the bare MC impedance or by the ideal-generator approximation.

Operational experience further confirms that longitudinal beam stability is sensitive to LLRF settings, with mode-zero instabilities encountered at several facilities. At the High Energy Photon Source (HEPS), increasing the proportional gain mitigated a dominant mode-zero instability~\cite{Xu2026HEPSLongitudinal}, whereas at the Swiss Light Source (SLS~2.0), reducing the LLRF loop bandwidths suppressed the instability~\cite{Stingelin2025SLSRF}; dedicated mode-zero feedback has also been implemented at MAX~IV to maintain longitudinal stability~\cite{McGinnis2019ModeZero}. These contrasting tuning responses underscore the sensitive, parameter-dependent influence of LLRF feedback on mode-zero stability.
In theoretical studies, MC feedback has been examined for the Robinson instability and dipole--quadrupole coupling in SOLEIL~II~\cite{Gamelin2025DoubleRF,Gamelin2024HarmonLIP}, as well as for the $D$-mode instability driven by a superconducting HC~\cite{He2023DMode,He2024DMode,Shen2025Feedback}; in addition, the MC fundamental-mode impedance has been included in dispersion analyses of HC-driven instabilities~\cite{Gamelin2025DoubleRF,He2024DMode}. 
These studies, however, do not isolate the closed-loop MC impedance as an independent instability driver within a bunch-lengthened double-rf equilibrium.

To address this gap, this work investigates the mode-zero instability driven by the closed-loop MC impedance. Since digital in-phase/quadrature (I/Q) PI feedback is currently the prevailing LLRF implementation in modern synchrotron light sources~\cite{Salom2008ALBALLRF,Daminelli2022SiriusRF,Zhao2008SSRFLLRF,Chang2017TPSDLLRF,STABLEPIFeedback}, we adopt it as the reference feedback architecture so that the results are representative of current machines. 
We develop a consistent framework in which the impedance used in frequency-domain stability analyses is constructed from the same feedback response implemented in time-domain tracking.
Under the assumption that the I and Q channels share identical PI gains, the controller reduces to a single complex transfer function, allowing the closed-loop MC impedance for frequency-domain analyses to be derived analytically in exact correspondence with the direct time-domain PI feedback implementation. 
In the frequency domain, we employ both a rigid-bunch dispersion relation~\cite{He2023DMode} and a Lebedev formulation derived from the linearized Vlasov equation~\cite{Alves2025Models}, the latter extended by phase-space partitioning for over-lengthened double-well equilibria following the approach of Xu~et~al.~\cite{Xu2025VlasovTMCI}. 
Time-domain results are obtained with self-consistent macroparticle tracking in STABLE~\cite{STABLEPIFeedback,STABLETracking}, while feedback-loop stability is independently screened via the Nyquist criterion~\cite{Nyquist1932Regeneration}.

Applying this framework to HALF, we compute two-dimensional PI-gain stability maps for superconducting and normal-conducting MC configurations. We show that the closed-loop MC impedance alone can drive mode-zero instability, and that the resulting stability constraints differ markedly between the superconducting and normal-conducting MC configurations and are strongly modulated by beam current and residual loop-phase offsets.
These results clarify the role of MC feedback in double-rf equilibria and provide a quantitative basis for selecting PI gains that maintain both beam and feedback-loop stability.

The remainder of this paper is organized as follows. Section~\ref{sec:methods} presents the theoretical and numerical methods, Sec.~\ref{sec:half} applies them to the HALF storage ring, and Sec.~\ref{sec:conclusion} concludes.

\section{Theory and Methods}
\label{sec:methods}

In this section, we introduce the three complementary approaches used to investigate mode-zero stability in the coupled beam--cavity--LLRF system: a rigid-bunch dispersion relation, a Lebedev formulation derived from the linearized Vlasov equation, and self-consistent macroparticle tracking with the STABLE code. Both frequency-domain models use the total longitudinal impedance $Z_{\mathrm{tot}}$, given by the sum of the closed-loop MC impedance and the passive HC impedance. As detailed in Sec.~\ref{sec:closed-loop}, this closed-loop MC impedance is derived from the same digital PI feedback model implemented in STABLE.

Throughout this work, we use the time convention $\exp(-\mathrm{i}\omega t)$. For a coherent perturbation with complex angular frequency $\Omega=\Omega_r+\mathrm{i}\Omega_i$, $\Omega_r$ is the coherent oscillation frequency and $\Omega_i$ is the growth rate. While the frequency-domain models yield $\Omega_i$ directly, tracking includes radiation damping and thus gives a net growth rate; adding the radiation-damping rate back recovers $\Omega_i$ for a consistent comparison across all three methods.

\subsection{Rigid-bunch dispersion relation}
\label{sec:rigid-bunch}

For $M$ equally spaced bunches of equal charge, the longitudinal rigid-bunch dispersion relation with finite bunch length effects can be written as~\cite{Bosch2001Robinson,He2024DMode}
\begin{equation}
\begin{split}
\Omega^2-\omega_g^2
={}&-\mathrm{i}\frac{eI_0\alpha_c}{E_0T_0}
\sum_{p=-\infty}^{+\infty}
\Bigl[
|F(\omega_p)|^2\,\omega_p Z_{\mathrm{tot}}(\omega_p) \\
&-|F(\omega_{p,\mu})|^2\,(\omega_{p,\mu}+\Omega)
Z_{\mathrm{tot}}(\omega_{p,\mu}+\Omega)
\Bigr],
\end{split}
\label{eq:point-bunch-dispersion}
\end{equation}
where $e$ is the elementary charge, $I_0$ is the average beam current, $\alpha_c$ is the momentum compaction factor, and $E_0$ is the nominal beam energy. The revolution period and angular revolution frequency are $T_0$ and $\omega_0=2\pi/T_0$, respectively. We define $\omega_p=pM\omega_0$ and $\omega_{p,\mu}=(pM+\mu)\omega_0$, where $p$ is an integer and $\mu$ is the coupled-bunch mode number. The synchrotron angular frequency due to the MC generator voltage is $\omega_g=\sqrt{e h \omega_0 \alpha_c V_g |\cos\phi_g|/(E_0 T_0)}$, where $h$ is the main rf harmonic number, $V_g$ is the generator voltage amplitude, and $\phi_g$ is its phase at the synchronous particle. The bunch form factor $F(\omega)$ is calculated from the self-consistent equilibrium bunch profile~\cite{Venturini2018Passive}. Since $|\Omega|\sigma_t\ll1$, where $\sigma_t$ is the rms bunch duration, we neglect $\Omega$ in the form factor but retain it in the cavity impedance, which can vary rapidly near resonance.

We consider only the coupled-bunch mode $\mu=0$ under full filling ($M=h$). Since the total longitudinal impedance $Z_{\mathrm{tot}}$ defined in Sec.~\ref{sec:closed-loop} is significant primarily near the MC and HC resonances, we retain only the harmonics $p\in\{-n_{\mathrm{hc}},-1,1,n_{\mathrm{hc}}\}$ in Eq.~\eqref{eq:point-bunch-dispersion}, where $n_{\mathrm{hc}}$ is the harmonic order of the passive HC.

To solve Eq.~\eqref{eq:point-bunch-dispersion} numerically, we rewrite it as $f(\Omega)=0$ and evaluate $|f(\Omega)|$ on a two-dimensional grid within a prescribed rectangular domain in the complex-frequency plane centered near the synchrotron frequency. Minima of $|f(\Omega)|$ are used to locate approximate roots~\cite{He2023DMode}, and the growth rate is taken as the largest $\Omega_i$ among these roots.

Previous studies have shown that the rigid-bunch dispersion approach agrees well with macroparticle tracking for the single-rf configuration of the Super Tau-Charm Facility~\cite{STCFRootSearch}, making it a fast reference model. Although the bunch form factor accounts for the finite bunch length, the rigid-bunch model neglects internal bunch dynamics, such as quadrupole oscillations. We therefore assess its applicability under substantial bunch lengthening by benchmarking its predictions against the Lebedev formulation and macroparticle tracking.

\subsection{Lebedev formulation with phase-space partitioning}
\label{sec:lebedev}
To capture the intrabunch dynamics and Landau damping neglected by the rigid-bunch model, we use the Lebedev formulation of the linearized Vlasov equation~\cite{Lebedev1968Coherent}. This approach has been applied to both single- and double-rf systems. Karpov et al.~\cite{Karpov2021LLD} used it to study the loss of Landau damping and obtained good agreement with measurements at the Large Hadron Collider. Intelisano et al.~\cite{Intelisano2025DoubleRF} extended the analysis to double-harmonic rf systems and compared their predictions with measurements at the CERN Proton Synchrotron and Super Proton Synchrotron. For diffraction-limited storage rings with double-rf systems, Alves~\cite{Alves2025Models} applied the Lebedev formulation to study HC-driven instabilities, including dipole--quadrupole mode coupling and PTBL. In this work, we account for digital PI feedback by including the closed-loop MC impedance in the Lebedev equation.

Following Refs.~\cite{Alves2025Models,Karpov2021LLD}, we briefly summarize the Lebedev formulation before describing the phase-space partitioning for double-well equilibria. The coherent eigenmodes satisfy
\begin{equation}
  \mathbf{B}_{\mu}(\Omega)\mathbf{Y}=0,
  \qquad
  \det\mathbf{B}_{\mu}(\Omega)=0,
  \label{eq:lebedev-eigenproblem}
\end{equation}
where $\mathbf{Y}$ is the vector of spectral amplitudes of the perturbation. The matrix elements are given by
\begin{equation}
  B_{pq}^{(\mu)}(\Omega)
  =
  \delta_{pq}
  +
  \mathrm{i}\kappa G_{pq}(\Omega)
  \frac{Z_{\mathrm{tot}}(\omega_{q,\mu}+\Omega)}{\omega_{q,\mu}},
  \label{eq:lebedev-matrix}
\end{equation}
where $\delta_{pq}$ is the Kronecker delta, $\kappa=2\pi e cI_0/(E_0T_0)$ is the intensity parameter, and $c$ is the speed of light. Here, $p$ and $q$ are integer harmonic indices, with $\omega_{q,\mu}=(qM+\mu)\omega_0$. Both indices run over the same harmonics retained in Sec.~\ref{sec:rigid-bunch}. For $\mu=0$, we omit the mode index in the response matrix elements $G_{pq}$ and the orbit-coupling coefficients $H_{m,p}$, which are given by
\begin{equation}
  G_{pq}(\Omega)
  =
  \int_{\mathcal D} dJ\,
  \frac{\partial\Psi_0}{\partial J}
  \sum_{m=1}^{m_{\max}}
  \frac{2m^2\omega_s(J)H_{m,p}(J)H_{m,q}^{*}(J)}
       {\Omega^2-m^2\omega_s^2(J)},
  \label{eq:lebedev-response}
\end{equation}
and
\begin{equation}
  H_{m,p}(J)
  =
  \frac{1}{2\pi}
  \int_0^{2\pi}
  \exp\!\left[
    \mathrm{i}m\phi
    +
    \mathrm{i}\frac{\omega_{p,\mu}}{c}\zeta(J,\phi)
  \right]d\phi.
  \label{eq:lebedev-orbit-coupling}
\end{equation}
Here, $J$ and $\phi$ are the action and angle variables, respectively, and $\mathcal D$ is the action domain. $\Psi_0(J)$ is the normalized equilibrium phase-space density, and $\zeta(J,\phi)$ is the longitudinal coordinate along the orbit. The amplitude-dependent synchrotron angular frequency $\omega_s(J)$ is determined by the self-consistent equilibrium potential. Since this potential includes the beam-induced fields, the small-amplitude synchrotron frequency may differ from $\omega_g$.

In Eq.~\eqref{eq:lebedev-response}, the positive and negative azimuthal harmonics are combined using the angle convention described in Appendix~\ref{app:lebedev}. We truncate the azimuthal expansion at $m_{\max}=10$, with $m=1$ and $m=2$ corresponding to the dipole and quadrupole harmonics, respectively. Since $|\Omega|\ll|\omega_{q,\mu}|$ and $|\Omega\zeta/c|\ll1$ over the bunch, we neglect $\Omega$ in the denominator of Eq.~\eqref{eq:lebedev-matrix} and in $H_{m,p}(J)$ but retain it in the cavity impedance.

For an over-lengthened double-well equilibrium, each Hamiltonian value above both well minima and below the internal barrier \(H_{\mathrm{b}}\) corresponds to two disconnected closed orbits, one in each well. Neglecting the secondary well in an unpartitioned treatment introduces substantial growth-rate errors relative to macroparticle tracking (see Appendix~\ref{app:lebedev}). To include both orbits in the response matrix, we adapt the phase-space partitioning scheme of Xu et al.~\cite{Xu2025VlasovTMCI} for the transverse mode-coupling instability to the longitudinal Lebedev formulation, defining action--angle coordinates separately for each region.

\begin{figure}[t]
  \centering
  \includegraphics[width=0.9\columnwidth]{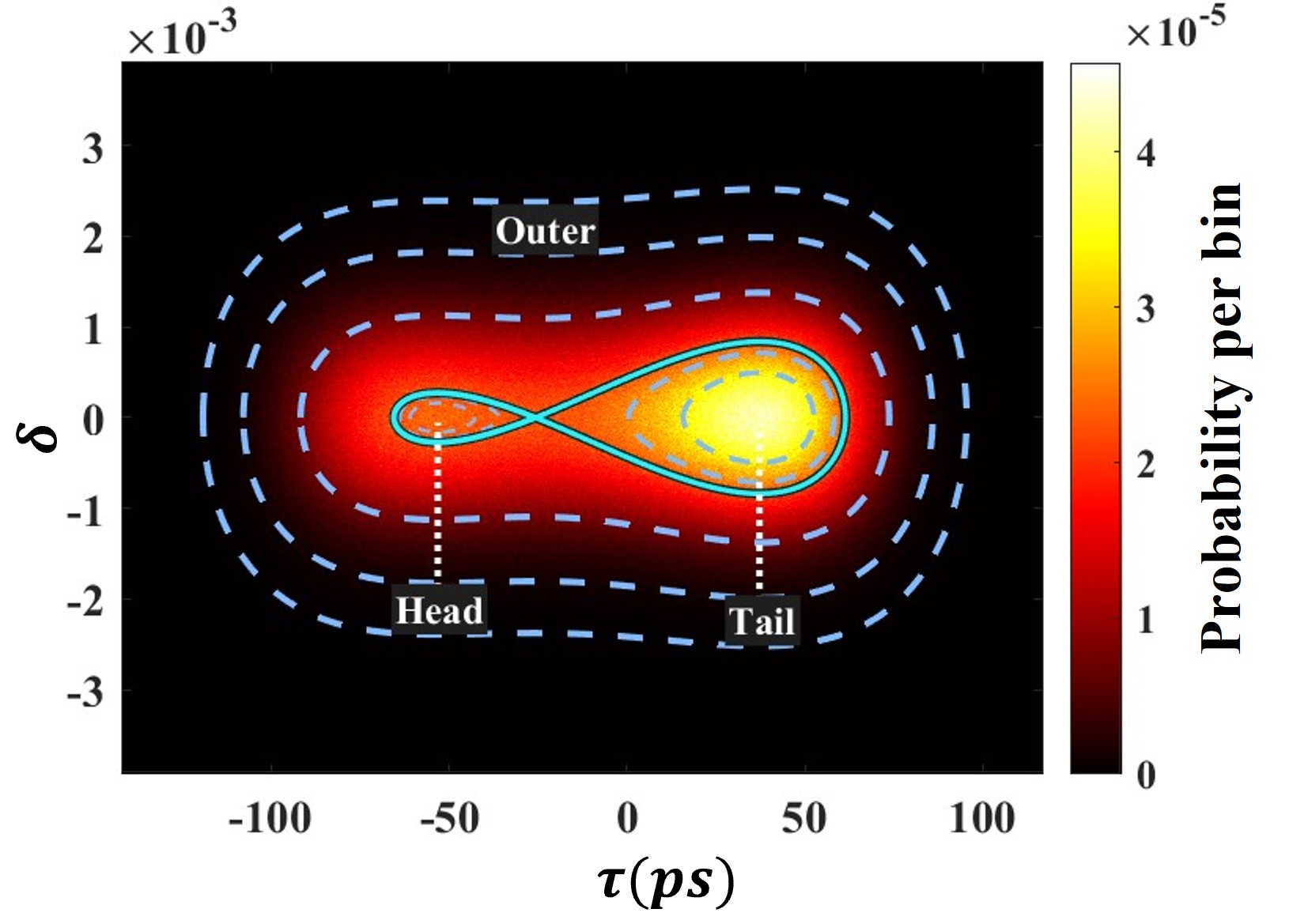}
  \caption{Phase-space partitioning of a self-consistent double-well equilibrium. The color scale indicates the probability per bin. The light-blue dashed curves represent Hamiltonian contours, and the solid cyan curve marks the internal separatrix.}
  \label{fig:phase-space-partition}
\end{figure}

As shown in Fig.~\ref{fig:phase-space-partition}, the internal separatrix divides the bound longitudinal phase space into three regions, denoted by Head, Tail, and Outer. We define $\tau>0$ as delayed arrival. The Head and Tail regions contain orbits confined to the wells at smaller and larger arrival-time offsets $\tau$, respectively. The Outer region contains closed orbits that span both wells above the internal energy barrier.

The responses of the three regions are combined as
\begin{equation}
  G_{pq}(\Omega)
  =
  \sum_a G_{pq}^{(a)}(\Omega),
  \label{eq:lebedev-response-multifamily}
\end{equation}
where $a$ denotes the Head, Tail, or Outer region. Each $G_{pq}^{(a)}$ is evaluated from Eq.~\eqref{eq:lebedev-response} using the action domain $\mathcal D_a$, equilibrium phase-space density $\Psi_{0,a}(J_a)$, trajectory $\zeta_a(J_a,\phi_a)$, and synchrotron angular frequency $\omega_{s,a}(J_a)$ for region $a$.

All regions share the same Hamiltonian energy reference and longitudinal coordinate $z=\zeta_a(J_a,\phi_a)=c\tau$. The equilibrium distribution is normalized over the entire phase space. Therefore, $\Psi_{0,a}$ already accounts for the relative population of each region, and no additional weighting is required in Eq.~\eqref{eq:lebedev-response-multifamily}. Since all regions couple through the same perturbed cavity field, they form a single collective eigenvalue problem. Details of the normalization, action definitions, and numerical implementation are given in Appendix~\ref{app:lebedev}.

\subsection{Macroparticle tracking}
\label{sec:tracking}

To benchmark the frequency-domain models and capture nonlinear beam dynamics, we perform time-domain macroparticle tracking with the GPU-accelerated STABLE code~\cite{STABLERepo}. Within STABLE, the MC and HC voltages are updated once per rf bucket, where the MC voltage includes both generator-driven and beam-induced contributions and the passive HC voltage is entirely beam-induced. The digital I/Q PI feedback loop is updated once per averaging window and follows the exact architecture, gain normalization, and delay stages modeled in Sec.~\ref{sec:closed-loop}, enabling a direct comparison with the frequency-domain stability boundaries in the $(K_p,K_i)$ plane.

Using the frequency-domain results as a guide, we first determine the approximate $(K_p, K_i)$ range that encloses the stability boundary and then perform macroparticle tracking over this range. For each $(K_p,K_i)$ setting, we track all bunches for up to \(10^5\) turns, using \(10^4\) macroparticles per bunch. Every 10 turns, we record the bunch-averaged centroid and the mean within-bunch rms length to monitor dipole and quadrupole oscillations. If the centroid deviates from its equilibrium reference by more than a prescribed threshold, we stop the tracking early to avoid unnecessary computation. In post-processing, we analyze the two signals independently to extract their oscillation frequencies and net growth rates, and then perform a joint fit to test whether they contain a common growing component, which would be a signature of dipole--quadrupole mode coupling.

Details of equilibrium generation, observable definitions, frequency-extraction and fitting procedures, radiation-damping corrections, and the stopping criterion are provided in Appendix~\ref{app:tracking-analysis}.

\subsection{Cavity impedance with feedback}
\label{sec:closed-loop}

\begin{figure*}[t]
  \centering
  \includegraphics[width=0.9\textwidth]{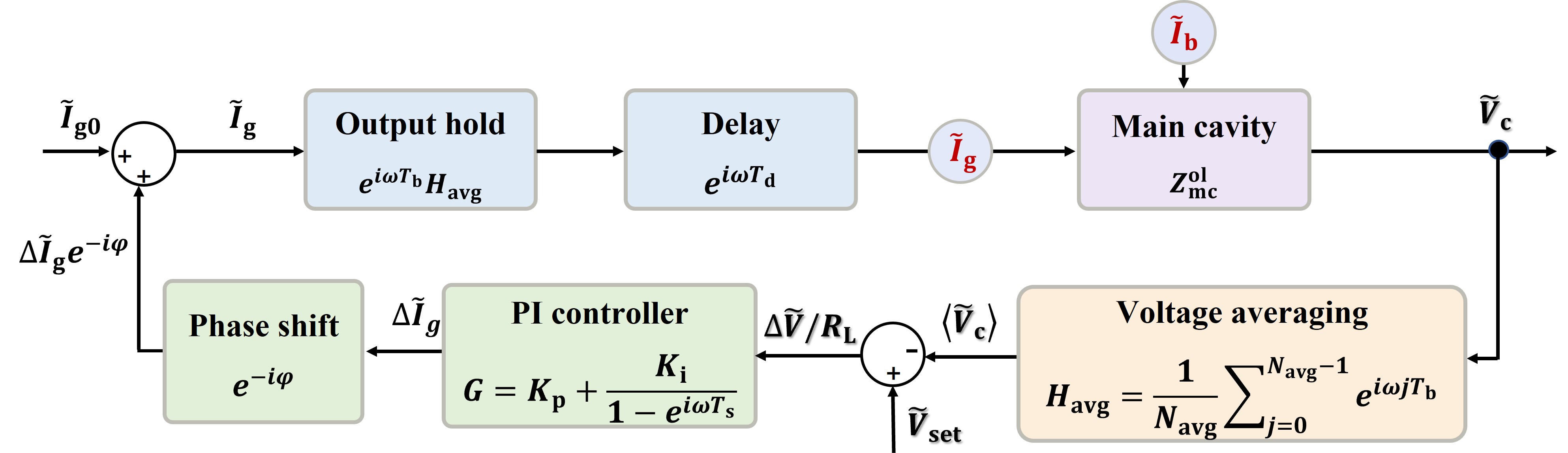}
  \caption{Block diagram of the digital I/Q PI cavity-voltage feedback loop implemented in STABLE under the $\exp(-\mathrm{i}\omega t)$ time convention, illustrating the closed-loop regulation of the main-cavity voltage $\tilde{V}_c$ in response to the beam current $\tilde{I}_b$ and nominal generator current $\tilde{I}_{g0}$.}
  \label{fig:closed-loop-impedance}
\end{figure*}

We derive the closed-loop MC impedance by combining its open-loop impedance with the digital feedback response implemented in STABLE~\cite{STABLEPIFeedback}. As shown in Fig.~\ref{fig:closed-loop-impedance}, the feedback loop consists of voltage averaging, a digital PI controller, a phase shift, an output hold, and an integer-bucket delay.

Ideally, phase compensation sets the feedback-path phase shift to zero at the rf carrier angular frequency $\omega_{\mathrm{rf}}$. To account for imperfect compensation, we introduce a static residual loop-phase offset $\varphi$ in the complex I/Q feedback signal. This offset is implemented by multiplying the complex PI correction by $e^{-\mathrm{i}\varphi}$, with $\varphi=0$ corresponding to ideal compensation.

The open-loop MC impedance and the passive HC impedance are
\begin{align}
  Z_{\mathrm{mc}}^{\mathrm{ol}}(\omega)
  &=
  \frac{R_{L,\mathrm{mc}}}
  {1+\mathrm{i}Q_{L,\mathrm{mc}}
  \left(
    \omega_{r,\mathrm{mc}}/\omega
    -\omega/\omega_{r,\mathrm{mc}}
  \right)},
  \label{eq:llrf-main-open-impedance}
  \\
  Z_{\mathrm{hc}}(\omega)
  &=
  \frac{R_{L,\mathrm{hc}}}
  {1+\mathrm{i}Q_{L,\mathrm{hc}}
  \left(
    \omega_{r,\mathrm{hc}}/\omega
    -\omega/\omega_{r,\mathrm{hc}}
  \right)},
  \label{eq:llrf-harmonic-impedance}
\end{align}
where $R_{L,i}$, $Q_{L,i}$, and $\omega_{r,i}$ are the loaded shunt impedance, loaded quality factor, and resonant angular frequency, respectively, for $i\in\{\mathrm{mc},\mathrm{hc}\}$. The corresponding resonance detunings are defined as $\Delta f_{r,\mathrm{mc}}=(\omega_{r,\mathrm{mc}}-\omega_{\mathrm{rf}})/(2\pi)$ and $\Delta f_{r,\mathrm{hc}}=(\omega_{r,\mathrm{hc}}-n_{\mathrm{hc}}\omega_{\mathrm{rf}})/(2\pi)$, where $n_{\mathrm{hc}}$ is the harmonic order of the HC relative to the main rf frequency.

The measured cavity-voltage phasor $\tilde{V}_c$ is averaged over $N_{\mathrm{avg}}$ consecutive rf-bucket samples, giving the averaging response
\begin{equation}
  H_{\mathrm{avg}}(\omega)
  =
  \frac{1}{N_{\mathrm{avg}}}
  \sum_{j=0}^{N_{\mathrm{avg}}-1}
  e^{\mathrm{i}\omega jT_b},
  \label{eq:llrf-voltage-average}
\end{equation}
where $T_b$ is the rf-bucket interval. The voltage error $\Delta\tilde{V}=\tilde{V}_{\mathrm{set}}-\langle\tilde{V}_c\rangle$, where $\tilde{V}_{\mathrm{set}}$ is the setpoint voltage, is normalized by $R_{L,\mathrm{mc}}$ into an equivalent current error $\Delta\tilde{V}/R_{L,\mathrm{mc}}$ and processed by the digital PI controller, whose dimensionless transfer function is
\begin{equation}
  G_{\mathrm{PI}}(\omega)
  =
  K_p+
  \frac{K_i}{1-e^{\mathrm{i}\omega T_s}},
  \label{eq:llrf-digital-pi}
\end{equation}
where $K_p$ and $K_i$ are the dimensionless proportional and integral gains, respectively, and the controller update period is $T_s=N_{\mathrm{avg}}T_b$. The resulting current correction $\Delta\tilde{I}_g$ then passes through the phase-shift stage.

At the summing junction shown in Fig.~\ref{fig:closed-loop-impedance}, the phase-shifted PI correction is added to the nominal generator current $\tilde{I}_{g0}$ to form the generator-current command $\tilde{I}_g$. The resulting command is held constant over $N_{\mathrm{avg}}$ consecutive rf buckets, giving the normalized same-frequency response of the output-hold stage
\begin{equation}
  H_{\mathrm{hold}}(\omega)
  =
  e^{\mathrm{i}\omega T_b}
  H_{\mathrm{avg}}(\omega).
  \label{eq:llrf-output-hold}
\end{equation}
The command buffer introduces an additional delay $T_d=dT_b$, where $d$ is a nonnegative integer denoting the buffer delay in bucket intervals. Thus, a command computed at bucket $n$ becomes effective starting at bucket $n+d+1$.

Sampling is synchronized such that $\omega_{\mathrm{rf}}T_b=2\pi$, where $\omega_{\mathrm{rf}}=2\pi f_{\mathrm{rf}}$. Since all sampling, update, and delay intervals are integer multiples of $T_b$, the discrete-time phase factors evaluated at the baseband frequency $\omega-\omega_{\mathrm{rf}}$ and at the absolute frequency $\omega$ are identical. We therefore express the feedback response directly in terms of the absolute frequency $\omega$ near $\omega_{\mathrm{rf}}$.

Combining the voltage-to-current normalization $1/R_{L,\mathrm{mc}}$ with the measurement-averaging, PI-controller, output-hold, and command-delay responses, together with the residual loop-phase offset, gives the effective feedback response:
\begin{equation}
  T_{\mathrm{eff}}(\omega)
  =
  \frac{1}{R_{L,\mathrm{mc}}}
  H_{\mathrm{avg}}^{\,2}(\omega)
  G_{\mathrm{PI}}(\omega)
  e^{\mathrm{i}\omega(T_d+T_b)}
  e^{-\mathrm{i}\varphi}.
  \label{eq:llrf-effective-feedback}
\end{equation}
The two factors of $H_{\mathrm{avg}}(\omega)$ arise from voltage averaging in the measurement path and the output-hold response, respectively.

The resulting closed-loop MC impedance is
\begin{equation}
  Z_{\mathrm{mc}}^{\mathrm{cl}}(\omega)
  =
  \frac{
    Z_{\mathrm{mc}}^{\mathrm{ol}}(\omega)
  }{
    1+
    T_{\mathrm{eff}}(\omega)
    Z_{\mathrm{mc}}^{\mathrm{ol}}(\omega)
  }.
  \label{eq:llrf-main-closed-impedance}
\end{equation}
The impedance near $-\omega_{\mathrm{rf}}$ follows from conjugate symmetry, $Z_{\mathrm{mc}}^{\mathrm{cl}}(-\omega^{*})=[Z_{\mathrm{mc}}^{\mathrm{cl}}(\omega)]^{*}$.

Finally, the total impedance is the sum of the closed-loop MC impedance and the passive HC impedance:
\begin{equation}
  Z_{\mathrm{tot}}(\omega)
  =
  Z_{\mathrm{mc}}^{\mathrm{cl}}(\omega)
  +
  Z_{\mathrm{hc}}(\omega).
  \label{eq:llrf-total-impedance}
\end{equation}
This total impedance $Z_{\mathrm{tot}}(\omega)$ is substituted into the two frequency-domain models described in Secs.~\ref{sec:rigid-bunch} and~\ref{sec:lebedev} to compute the mode-zero growth rates for a given set of cavity and feedback parameters. Independently of the beam-stability analysis, the stability of the feedback loop itself is assessed from the MC open-loop transfer function $T_{\mathrm{eff}}(\omega)Z_{\mathrm{mc}}^{\mathrm{ol}}(\omega)$ in Eq.~\eqref{eq:llrf-main-closed-impedance} using the Nyquist criterion, as detailed in Appendix~\ref{app:nyquist}.

\section{Application to the HALF storage ring}
\label{sec:half}
\begin{table*}[t]
  \caption{HALF main storage-ring and rf parameters related to the longitudinal dynamics analysis.}
  \label{tab:half-parameters}
  \centering
  \small
  \setlength{\tabcolsep}{5pt}
  \setlength{\arrayrulewidth}{0.4pt}
  \setlength{\doublerulesep}{1.5pt}
  \renewcommand{\arraystretch}{1.05}

  \begin{tabular*}{\textwidth}
    {@{\extracolsep{\fill}}lcccc@{}}
    \hline\hline

    \rule{0pt}{2.5ex}
    Parameter
    & Symbol
    & Unit
    & \multicolumn{2}{c}{Value} \\[2pt]
    \hline

    Beam energy
    & $E_0$ & GeV
    & \multicolumn{2}{c}{$2.2$} \\

    Circumference
    & $C$ & m
    & \multicolumn{2}{c}{$479.86$} \\

    rf frequency
    & $f_{\mathrm{rf}}$ & MHz
    & \multicolumn{2}{c}{$499.8$} \\

    Revolution period
    & $T_0$ & $\mu\mathrm{s}$
    & \multicolumn{2}{c}{$1.60064$} \\

    rf harmonic number
    & $h$ & ---
    & \multicolumn{2}{c}{$800$} \\

    Beam current
    & $I_0$ & A
    & \multicolumn{2}{c}{$0.35$} \\

    Momentum compaction factor
    & $\alpha_c$ & ---
    & \multicolumn{2}{c}{$9.4\times10^{-5}$} \\

    Relative rms energy spread
    & $\sigma_\delta$ & ---
    & \multicolumn{2}{c}{$7.44\times10^{-4}$} \\

    Natural rms bunch length
    & $\sigma_{\tau0}$ & ps
    & \multicolumn{2}{c}{$7.16$} \\

    Energy loss per turn
    & $U_0$ & keV
    & \multicolumn{2}{c}{$380$} \\

    Longitudinal damping rate
    & $1/\tau_z$ & $\mathrm{s^{-1}}$
    & \multicolumn{2}{c}{$71$} \\

    \hline
    \multicolumn{3}{l}{
      \rule{0pt}{2.5ex}Main-cavity parameters
    }
    & Superconducting
    & Normal-conducting \\[2pt]
    \hline

    Total voltage
    & $V_{\mathrm{rf}}$ & MV
    & $1.2$ & $1.2$ \\

    Number of main cavities
    & $N_{\mathrm{cav}}$ & ---
    & $1$ & $4$ \\

    $R/Q$ per cavity
    & $(R/Q)_{\mathrm{mc}}$ & $\Omega$
    & $45$ & $120$ \\

    Loaded quality factor
    & $Q_{L,\mathrm{mc}}$ & ---
    & $1.1\times10^{5}$ & $6.7\times10^{3}$ \\

    Nominal loading angle
    & --- & deg
    & $-10$ & $-10$ \\

    Main-cavity detuning
    & $\Delta f_{r,\mathrm{mc}}$ & kHz
    & $-7$ & $-76.9$ \\

    \hline
    \multicolumn{5}{l}{
      \rule{0pt}{2.5ex}Passive harmonic-cavity parameters
    } \\[2pt]
    \hline

    Number of harmonic cavities
    & $N_{\mathrm{hc}}$ & ---
    & \multicolumn{2}{c}{$1$} \\

    Harmonic order
    & $n_{\mathrm{hc}}$ & ---
    & \multicolumn{2}{c}{$3$} \\

    $R/Q$
    & $(R/Q)_{\mathrm{hc}}$ & $\Omega$
    & \multicolumn{2}{c}{$40.5$} \\

    Loaded quality factor
    & $Q_{L,\mathrm{hc}}$ & ---
    & \multicolumn{2}{c}{$4.0\times10^{8}$} \\

    Detuned for $\sim 3\sigma_{\tau0}$
    & $\Delta f_{r,\mathrm{hc}}$ & kHz
    & \multicolumn{2}{c}{$60$} \\

    \hline\hline
  \end{tabular*}
\end{table*}

We analyze the mode-zero stability for superconducting and normal-conducting MC configurations at HALF, a $2.2\text{-GeV}$ fourth-generation diffraction-limited storage ring~\cite{HALF2022Design}. Its baseline rf system uses a single-cell $500\text{-MHz}$ superconducting MC and a $1.5\text{-GHz}$ passive superconducting HC~\cite{Wei2026HALFHarmonic}, while four normal-conducting MCs were also considered during design; their characteristic parameters are close to those of the normal-conducting cavities employed at SLS~2.0~\cite{SLS2021TDR} and Diamond-II~\cite{Gu2024DiamondIIRF}.

Both configurations share the same passive HC and digital PI feedback model, and have a total MC voltage of \(1.2\,\mathrm{MV}\), provided by one superconducting MC or by four identical normal-conducting MCs represented by their combined impedance. Unless otherwise stated, we assume a uniform fill of all rf buckets at $350\,\mathrm{mA}$, a nominal MC loading angle of $-10^\circ$, an averaging window of $N_{\mathrm{avg}}=200$ buckets giving $T_s\simeq0.40\,\mu\mathrm{s}$, a total feedback-loop delay of approximately $2\,\mu\mathrm{s}$, and zero residual loop phase, $\varphi=0$. Table~\ref{tab:half-parameters} lists the ring and cavity parameters.

\begin{figure}[t]
  \centering
  \includegraphics[width=0.9\columnwidth]{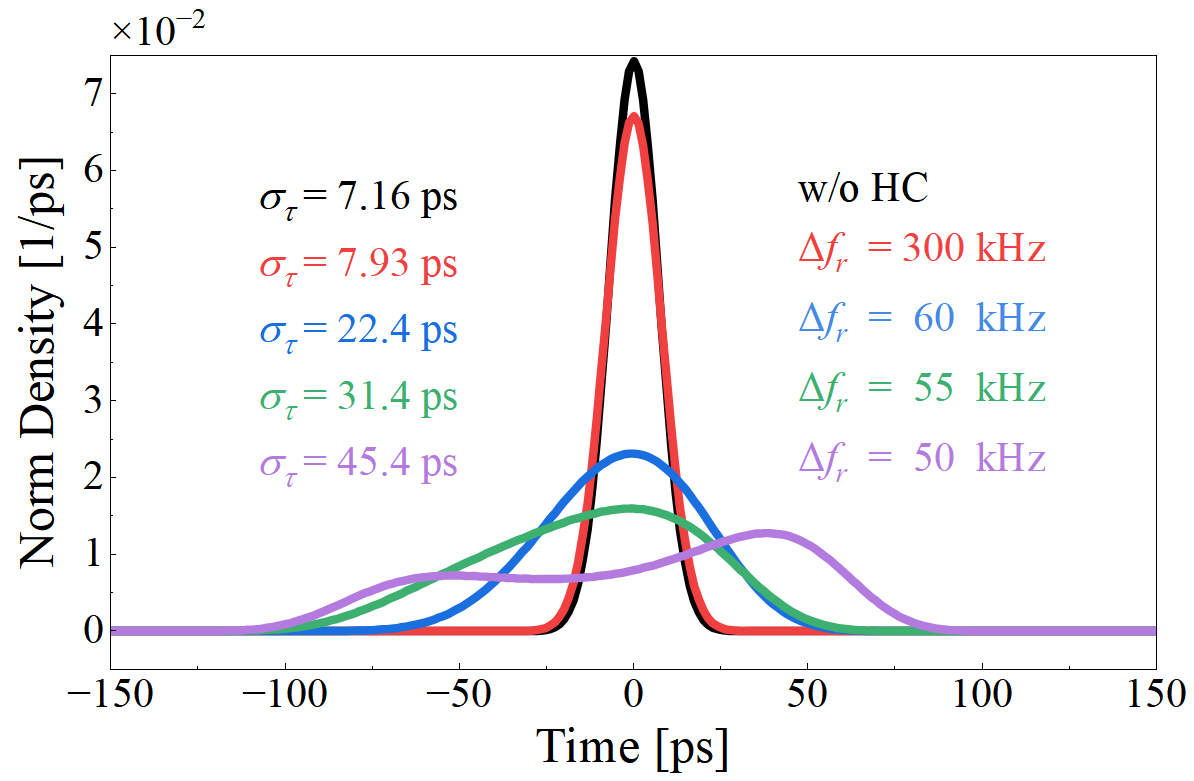}
  \caption{Equilibrium longitudinal bunch profiles for a uniform $350\,\mathrm{mA}$ fill at $V_{\mathrm{rf}}=1.2\,\mathrm{MV}$, common to both MC configurations. HC detunings of $300$, $60$, $55$, and $50\,\mathrm{kHz}$ yield rms bunch durations of $7.93$, $22.4$, $31.4$, and $45.4\,\mathrm{ps}$, with a double-well profile at $50\,\mathrm{kHz}$, compared with $7.16\,\mathrm{ps}$ without the HC.}
  \label{fig:longitudinal-distributions}
\end{figure}

We consider four HC detunings relative to $3f_{\mathrm{rf}}$, namely $300$, $60$, $55$, and $50\,\mathrm{kHz}$, spanning regimes from weak bunch lengthening to a double-well equilibrium, as shown in Fig.~\ref{fig:longitudinal-distributions}. Decreasing the detuning from $300$ to $50\,\mathrm{kHz}$ increases the rms bunch duration from $7.93$ to $45.4\,\mathrm{ps}$, approximately $6.3$ times the natural rms duration, and produces a double-well profile at $50\,\mathrm{kHz}$.

\begin{figure*}[t]
  \centering
  \includegraphics[width=0.9\textwidth]{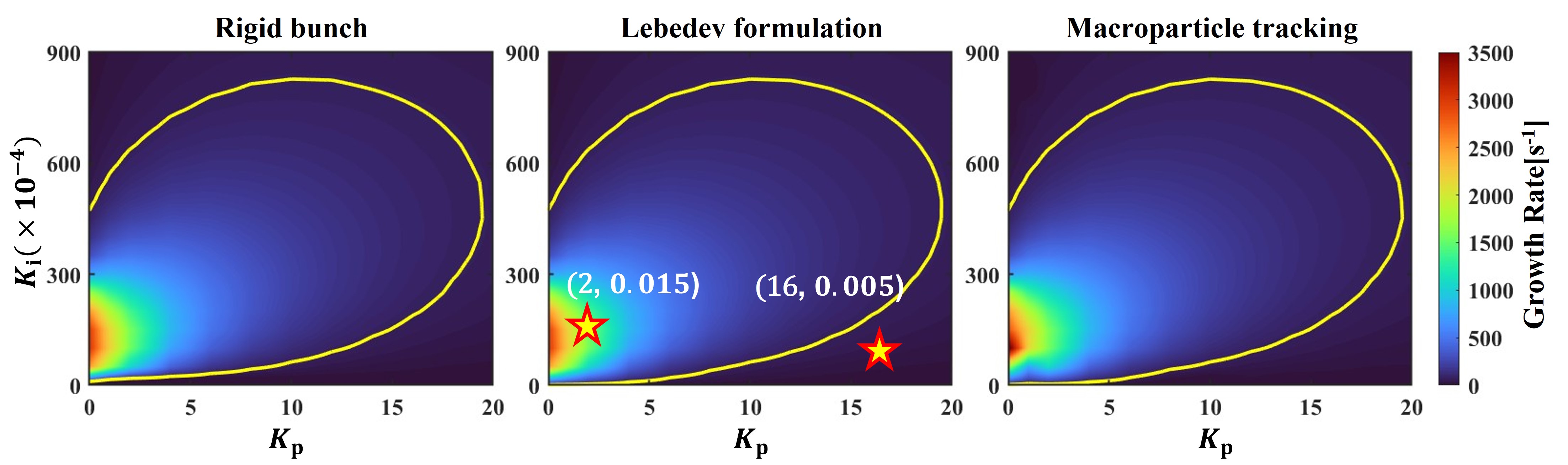}
  \caption{Mode-zero growth rates in the $(K_p,K_i)$ plane for the HALF superconducting MC configuration at $350\,\mathrm{mA}$, $\varphi=0$, and an HC detuning of $300\,\mathrm{kHz}$. From left to right: rigid-bunch dispersion relation, Lebedev formulation, and macroparticle tracking. Yellow curves mark the $71\,\mathrm{s^{-1}}$ beam stability boundary. Red stars mark the gain settings $(2,0.015)$ and $(16,0.005)$, whose closed-loop MC impedances are compared in Fig.~\ref{fig:half-sc-impedance}.}
  \label{fig:half-sc-gain-scan}
\end{figure*}

For each case, we scan the PI gains $K_p$ and $K_i$ to evaluate both feedback-loop stability, determined via the Nyquist criterion, and mode-zero beam stability. Within the feedback-stable domain, settings with mode-zero growth rates $\Omega_i$ below the longitudinal radiation-damping rate $1/\tau_z\simeq71\,\mathrm{s^{-1}}$ satisfy both criteria, with $\Omega_i=1/\tau_z$ defining the mode-zero stability boundary.

\subsection{Case of a superconducting main cavity}
\label{sec:half-sc}

\subsubsection{Mode-zero growth rates and impedance interpretation}
\label{sec:half-sc-mode-zero}

To examine the effect of MC feedback on mode-zero growth, we first consider the superconducting MC at an HC detuning of $300\,\mathrm{kHz}$, where bunch lengthening is negligible. We scan the PI gains over $0\leq K_p\leq20$ and $0\leq K_i\leq0.09$, a range confirmed by Nyquist analysis to be feedback-stable. 
Figure~\ref{fig:half-sc-gain-scan} compares the growth rates from the rigid-bunch dispersion relation, the Lebedev formulation, and macroparticle tracking. All three methods yield similar growth-rate distributions and nearly identical stability boundaries that are approximately semi-elliptical, indicating that the rigid-bunch approximation describes mode-zero growth well in this weak-lengthening regime.

The dependence of mode-zero growth on the PI gains is nonmonotonic, with the largest growth rates of order $10^3\,\mathrm{s^{-1}}$ occurring at $K_p\lesssim2$ and $K_i\sim10^{-2}$.
For fixed $K_p$, the growth rate generally peaks at an intermediate $K_i$, whereas the effect of increasing $K_p$ depends on $K_i$. At low $K_i$, such as $K_i=0.015$, increasing $K_p$ lowers the growth rate below the radiation-damping threshold, qualitatively consistent with the HEPS results~\cite{Xu2026HEPSLongitudinal}. 
At higher $K_i$, such as $K_i=0.07$, increasing $K_p$ from zero first destabilizes and then restabilizes mode zero; this initial destabilization is in qualitative agreement with SOLEIL~II simulations in which increasing the proportional gain triggers a dipole Robinson instability near threshold~\cite{Gamelin2025DoubleRF}.

\begin{figure}[!b]
  \centering
  \includegraphics[width=0.9\columnwidth]{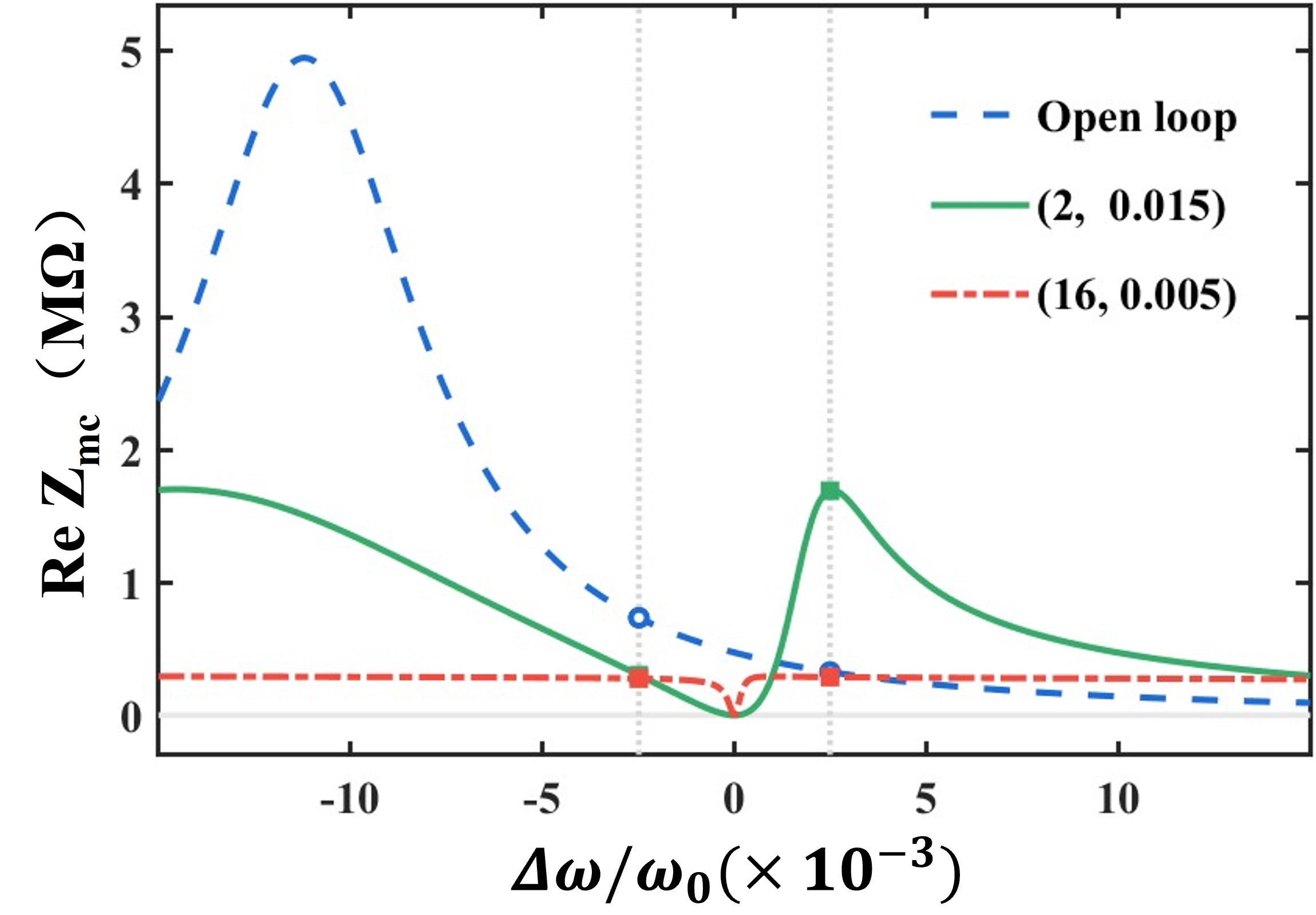}
  \caption{Real parts of the MC impedance without feedback (blue) and with PI feedback at $(K_p,K_i)=(2,0.015)$ (green) and $(16,0.005)$ (red), corresponding to the starred gain settings in Fig.~\ref{fig:half-sc-gain-scan}. The frequency offset $\Delta\omega=\omega-\omega_{\mathrm{rf}}$ is normalized to $\omega_0$. Vertical dotted lines mark the reference sidebands at $\Delta\omega=\pm\omega_{s,\mathrm{ref}}$, where $\omega_{s,\mathrm{ref}}$ is the single-rf synchrotron angular frequency.}
  \label{fig:half-sc-impedance}
\end{figure}

The sideband asymmetry of the MC impedance in Fig.~\ref{fig:half-sc-impedance} provides a qualitative explanation of these stability differences. 
Without feedback, the resistive impedance is larger at the lower reference sideband than at the upper one, consistent with dipole Robinson damping in a negatively detuned MC~\cite{Bosch2001Robinson}. 
At $(K_p,K_i)=(2,0.015)$, PI feedback reduces the resistive impedance at the lower reference sideband and enhances it near the upper one, reversing the asymmetry and favoring antidamping, which accounts for the large growth rate at this setting. By contrast, at $(K_p,K_i)=(16,0.005)$, the feedback flattens the resistive part to nearly equal values at both sidebands, keeping the net MC contribution small and mode-zero growth below the radiation-damping threshold.

\subsubsection{Impact of harmonic-cavity detuning}
\label{sec:half-sc-detuning}

\begin{figure}[hbp]
  \centering
  \includegraphics[width=0.9\columnwidth]{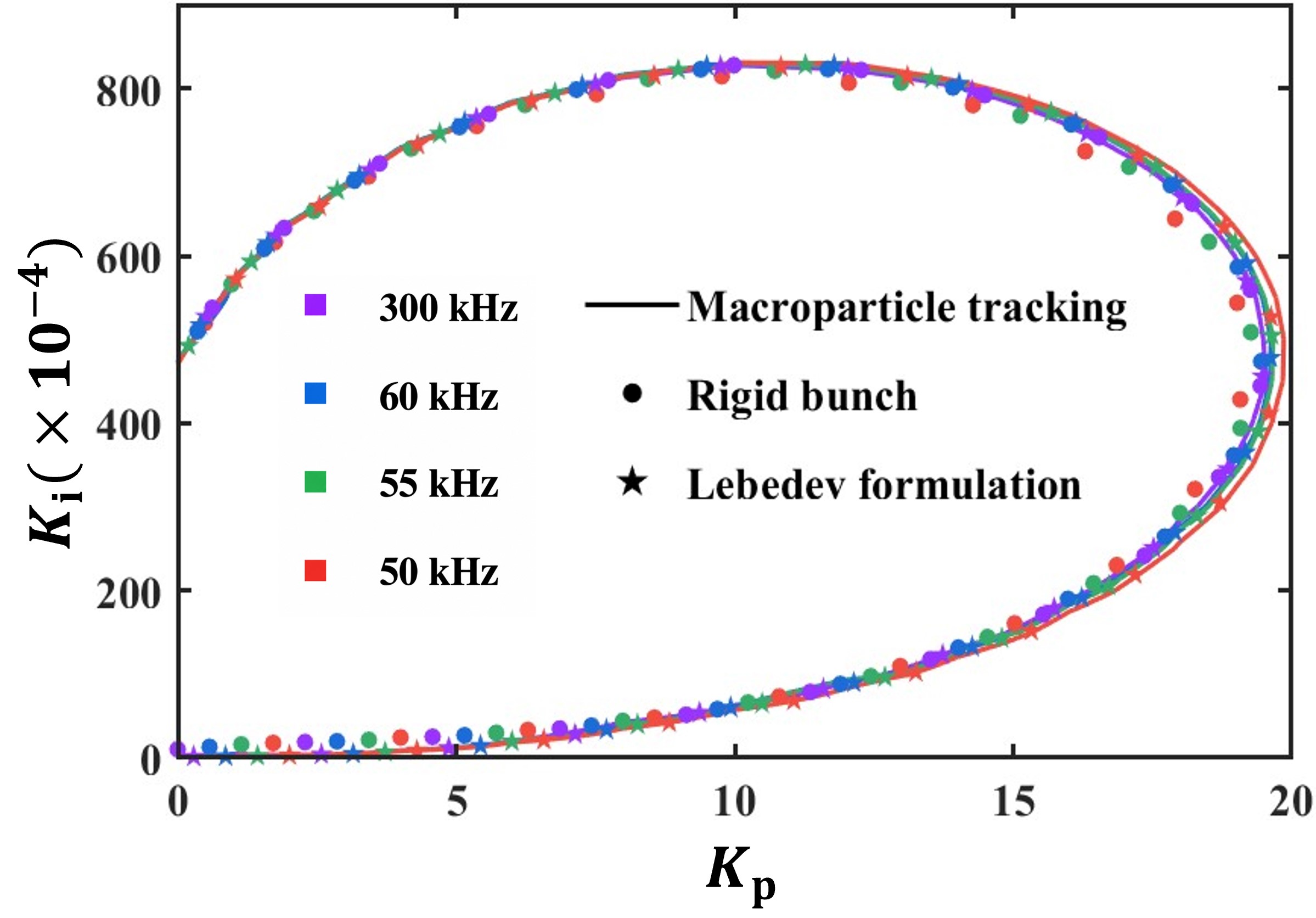}
    \caption{Mode-zero stability boundaries ($71\,\mathrm{s^{-1}}$ contours) for the HALF superconducting MC at $350\,\mathrm{mA}$, $\varphi=0$, and HC detunings of $300$ (purple), $60$ (blue), $55$ (green), and $50\,\mathrm{kHz}$ (red). Solid curves, circles, and stars denote macroparticle tracking, rigid-bunch, and Lebedev results, respectively.}
  \label{fig:half-sc-threshold-detuning}
\end{figure}

We next examine whether stronger bunch lengthening alters the mode-zero stability boundary. Using the $300\,\mathrm{kHz}$ weak-lengthening case as a reference, we repeat the PI gain scan at the remaining three HC detunings, as shown in Fig.~\ref{fig:half-sc-threshold-detuning}.

Despite the increase in rms bunch duration from $7.93$ to $45.4\,\mathrm{ps}$, the stability boundaries remain closely aligned across all four detunings. Together with the preceding impedance analysis, this weak sensitivity to HC detuning confirms that MC feedback is the primary driver of the broad mode-zero unstable region.

At each detuning, the Lebedev calculations agree well with macroparticle tracking throughout, while the rigid-bunch model reproduces the overall boundary shape, with its largest local deviation at $50\,\mathrm{kHz}$ and large $K_p$. For this superconducting MC configuration, intrabunch dynamics therefore have only a limited effect on the mode-zero stability threshold.

\subsubsection{Impact of beam current}
\label{sec:half-sc-current}
\begin{figure}[!b]
  \centering
  \includegraphics[width=0.9\columnwidth]{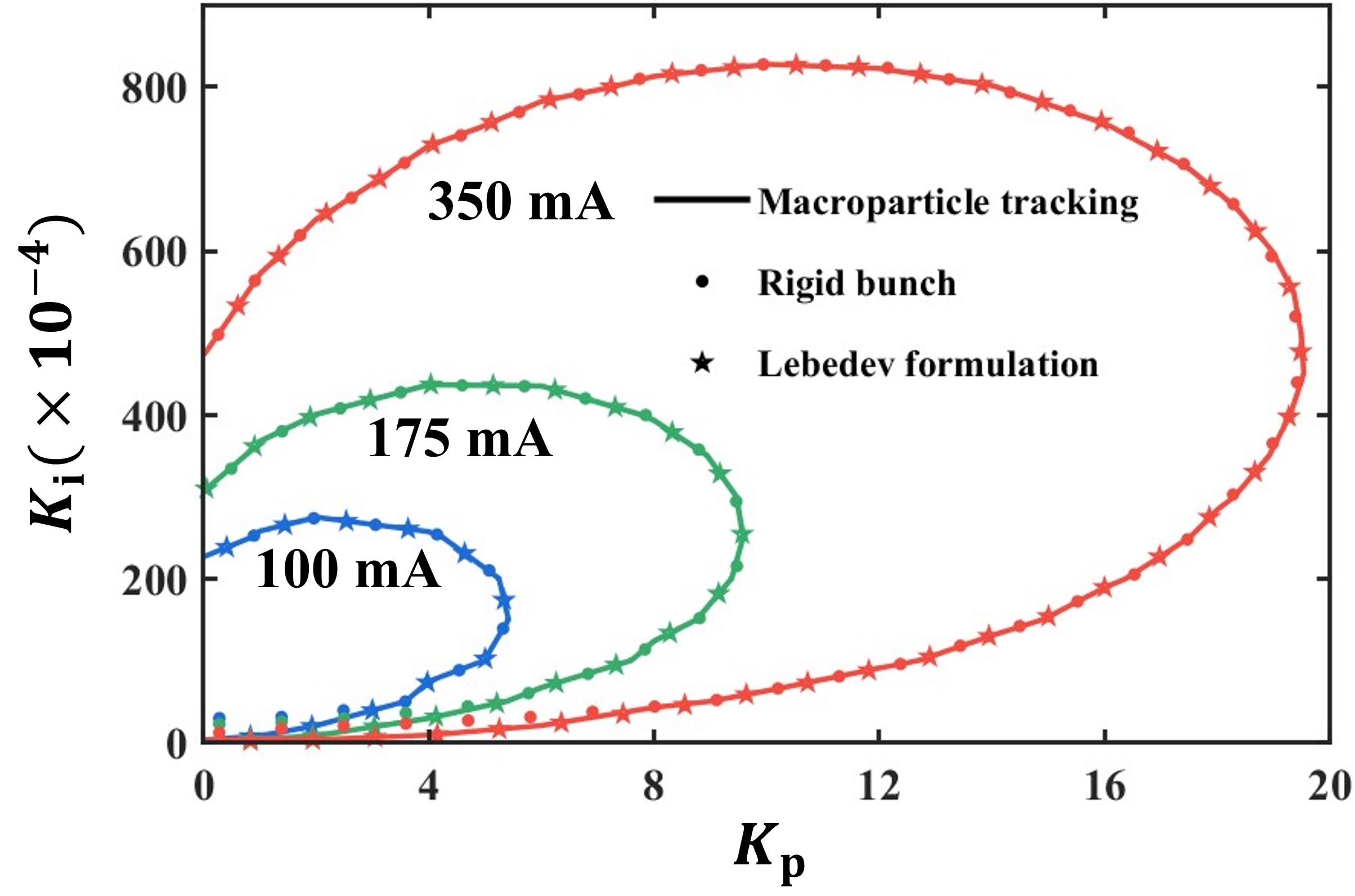}
  \caption{Mode-zero stability boundaries ($71\,\mathrm{s^{-1}}$ contours) for the HALF superconducting MC at $\varphi=0$, an HC detuning of $60\,\mathrm{kHz}$, and beam currents of $100$ (blue), $175$ (green), and $350\,\mathrm{mA}$ (red). Solid curves, circles, and stars denote macroparticle tracking, rigid-bunch, and Lebedev results, respectively.}
  \label{fig:half-sc-threshold-current}
\end{figure}

To assess how beam current affects mode-zero stability, we repeat the PI gain scan at $100$ and $175\,\mathrm{mA}$ and compare the results with the $350\,\mathrm{mA}$ case. The HC detuning is held at its nominal value of $60\,\mathrm{kHz}$, while the MC detuning is adjusted at each current to maintain a $-10^\circ$ loading angle. Figure~\ref{fig:half-sc-threshold-current} shows the resulting stability boundaries, with all three methods in good agreement at each current.

Increasing the beam current expands the mode-zero unstable region toward larger $K_p$ and $K_i$. At $K_i=0.02$, for example, the proportional gain required to restore stability rises from about $5$ at $100\,\mathrm{mA}$ to $9$ at $175\,\mathrm{mA}$ and $16$ at $350\,\mathrm{mA}$. Because the beam-driven growth rate scales with current, stronger feedback is needed to keep the mode-zero growth rate below the radiation-damping threshold. PI gain selection should therefore account for the full operating current range, even at a fixed MC loading angle.

\begin{figure}[t]
  \centering
  \includegraphics[width=0.85\columnwidth]{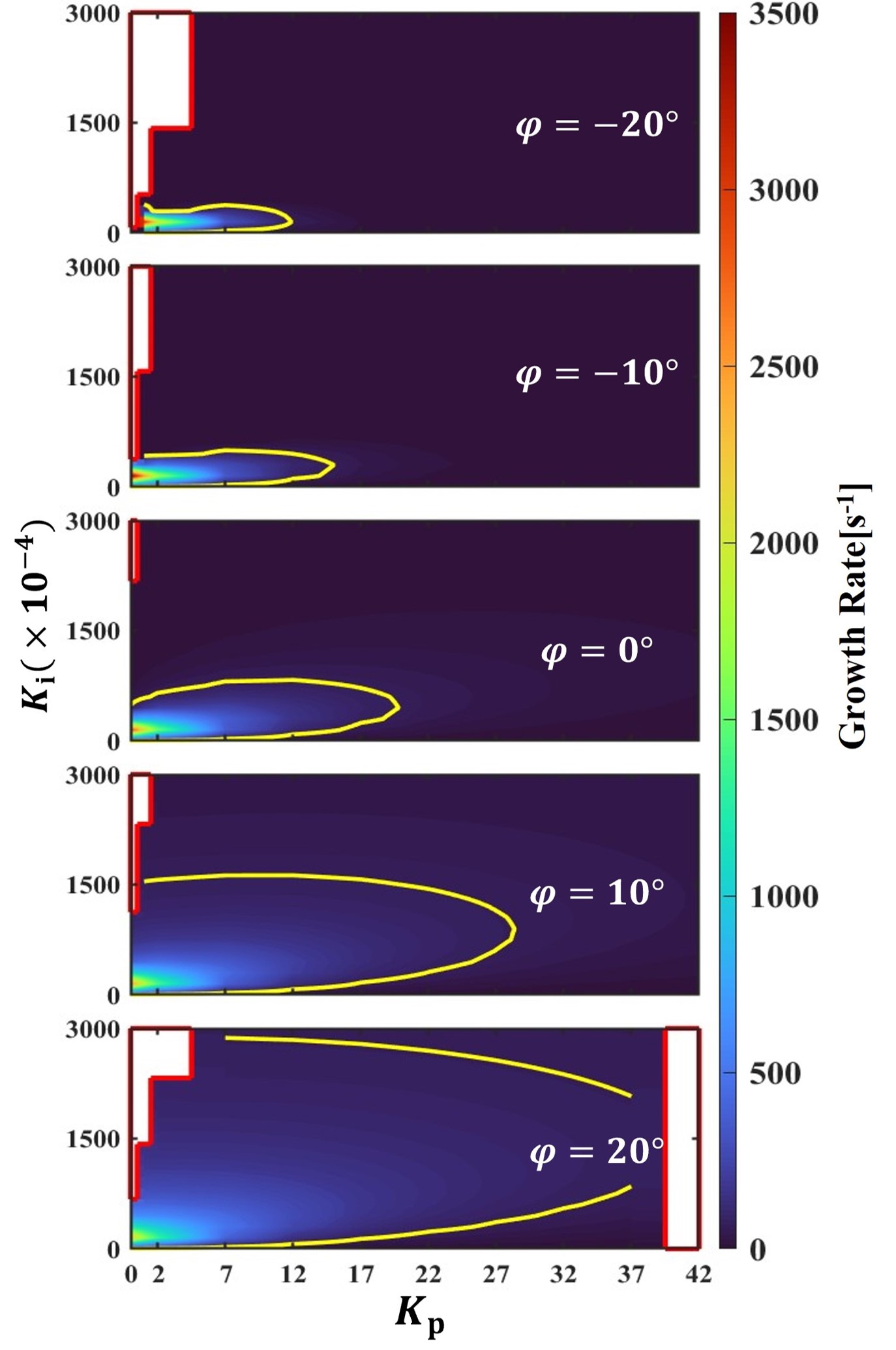}
  \caption{Mode-zero growth-rate maps from the Lebedev formulation for the HALF superconducting MC at $350\,\mathrm{mA}$ and an HC detuning of $60\,\mathrm{kHz}$, with residual loop-phase offsets of $-20^\circ$, $-10^\circ$, $0^\circ$, $10^\circ$, and $20^\circ$ from top to bottom. Yellow contours mark the $71\,\mathrm{s^{-1}}$ radiation-damping rate, red curves denote the Nyquist feedback-loop stability boundaries, and white regions indicate loop-unstable settings.}
  \label{fig:half-sc-phase}
\end{figure}

\begin{figure*}[!t]
  \centering
  \includegraphics[width=0.85\textwidth]{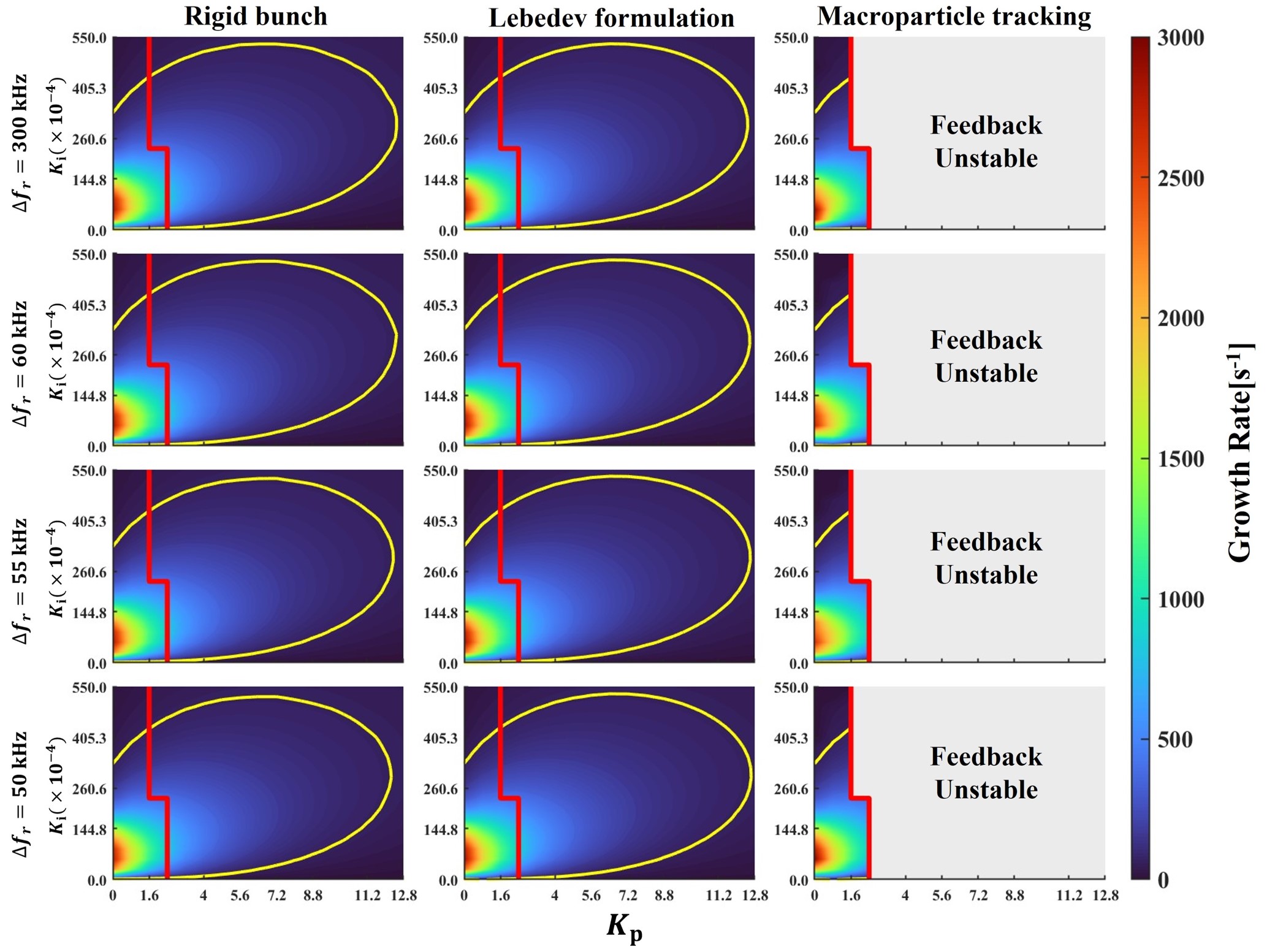}
  \caption{Mode-zero growth rates in the $(K_p,K_i)$ plane for the HALF normal-conducting MC configuration at $350\,\mathrm{mA}$ and $\varphi=0$. From left to right: rigid-bunch dispersion relation, Lebedev formulation, and macroparticle tracking. From top to bottom: HC detunings of $300$, $60$, $55$, and $50\,\mathrm{kHz}$. Red curves mark the Nyquist feedback-loop stability boundary (stable to the left), gray shading indicates feedback-loop instability in tracking, and yellow curves mark the $71\,\mathrm{s^{-1}}$ growth-rate contours.}
  \label{fig:half-nc-gain-scan}
\end{figure*}

\subsubsection{Impact of the residual loop-phase offset}
\label{sec:half-sc-phase}

The preceding analyses assume ideal phase compensation ($\varphi=0$). We now examine how a residual loop-phase offset $\varphi$ affects both feedback-loop stability and mode-zero beam stability. Fixing the beam current at $350\,\mathrm{mA}$ and the HC detuning at $60\,\mathrm{kHz}$, we vary $\varphi$ from $-20^\circ$ to $20^\circ$ in $10^\circ$ steps. Figure~\ref{fig:half-sc-phase} shows the resulting stability boundaries and mode-zero growth-rate maps calculated with the Lebedev formulation over $0\leq K_p\leq42$ and $0\leq K_i\leq0.3$.

Residual phase offsets expand the feedback-loop unstable region, particularly for positive $\varphi$. As $\varphi$ departs from zero in either direction, the loop-unstable region at small $K_p$ grows, and at $\varphi=20^\circ$ an additional unstable band emerges at large $K_p$. Gain settings in these regions must be excluded regardless of the mode-zero growth rate.

Within the feedback-stable domain, positive and negative phase offsets affect mode-zero stability in opposite ways. Positive offsets ($\varphi=10^\circ$ and $20^\circ$) expand the unstable region toward larger $K_p$ and $K_i$, shrinking the viable operating space. By contrast, negative offsets ($\varphi=-10^\circ$ and $-20^\circ$) contract this region toward the origin, enlarging the usable stable domain. This contrast arises from the phase rotation of the effective feedback response in Eq.~\eqref{eq:llrf-effective-feedback}, which modifies the closed-loop MC impedance.

In practice, a modest negative phase adjustment can expand the stable operating region, although feedback-loop instability limits the available tuning range. Loop-phase tuning has similarly been used to improve longitudinal stability at other facilities; at the Taiwan Photon Source, introducing a phase rotation after the PI controller suppressed synchrotron oscillations and enabled stable operation at $500\,\mathrm{mA}$~\cite{Chang2023TPSPhase}. For HALF, the chosen PI gains should therefore maintain adequate margin from both stability boundaries over the expected range of residual phase offsets.

\subsection{Case of normal-conducting main cavities}
\label{sec:half-nc}
We next investigate the normal-conducting MC configuration, using the same computational methods, digital PI feedback model, and HC detunings as in the superconducting case. The beam current is fixed at $350\,\mathrm{mA}$, and ideal loop-phase compensation is assumed.

\begin{figure*}[t]
  \centering  
  \includegraphics[width=0.85\textwidth]{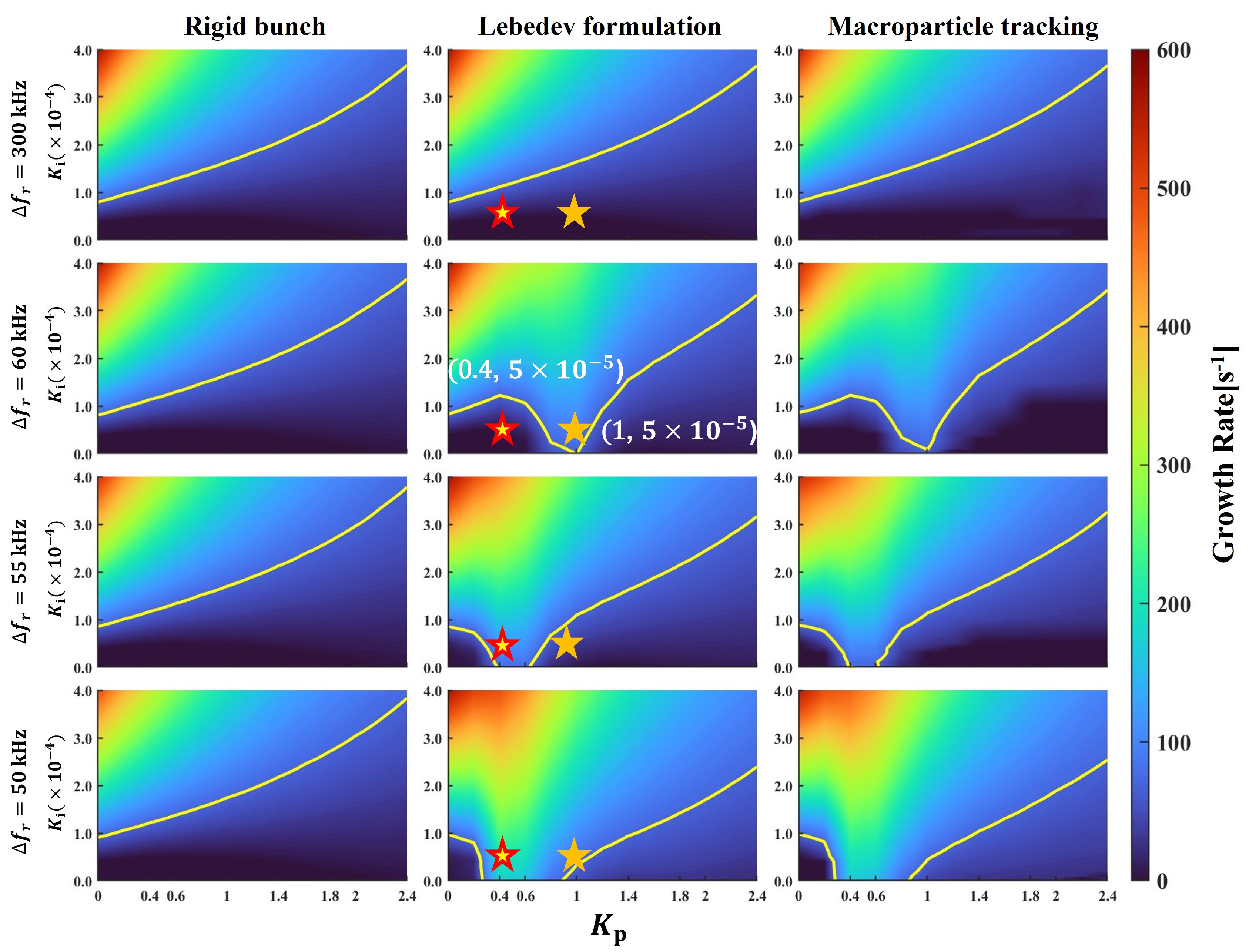}
  \caption{Mode-zero growth rates at small $K_i$ for the HALF normal-conducting MC configuration at $350\,\mathrm{mA}$ and $\varphi=0$. Columns show rigid-bunch, Lebedev, and macroparticle tracking results from left to right. HC detunings are $300$, $60$, $55$, and $50\,\mathrm{kHz}$ from top to bottom. Yellow curves mark the $71\,\mathrm{s^{-1}}$ growth-rate contour. In the Lebedev panels, red and yellow stars mark the two settings used for the following HC detuning scans, $K_p=0.4$ and $K_p=1$, respectively, both at $K_i=5\times10^{-5}$.}
  \label{fig:half-nc-low-ki}
\end{figure*}

\subsubsection{Mode-zero growth rates and closed-loop feedback stability}
\label{sec:half-nc-mode-zero}
Figure~\ref{fig:half-nc-gain-scan} shows the mode-zero growth-rate maps over $0\leq K_p\leq12.8$ and $0\leq K_i\leq0.055$. Compared with the superconducting MC, the most notable difference for the normal-conducting MCs is a substantially narrower closed-loop feedback-stable $K_p$ range. Quantitatively, the Nyquist boundary closely matches the onset of feedback-loop instability in macroparticle tracking, with the maximum feedback-stable $K_p$ decreasing from about $2.4$ to $1.6$ as $K_i$ increases; by contrast, for the superconducting MC at an HC detuning of $60\,\mathrm{kHz}$ and $\varphi=0$, the feedback-stable domain extends to the scan limit of $K_p=42$, as shown in Fig.~\ref{fig:half-sc-phase}.
This difference arises from the fact that the loaded quality factor $Q_{L,\mathrm{mc}}$ of the normal-conducting MCs is more than an order of magnitude lower: for proportional rf feedback at a fixed rf frequency and loop delay, the maximum stable gain scales inversely with $R/Q$~\cite{Damerau2026RFFeedback}, so under the $R_{L,\mathrm{mc}}$ normalization in Eq.~\eqref{eq:llrf-effective-feedback}, the upper limit on $K_p$ scales approximately with $Q_{L,\mathrm{mc}}$.

Within the feedback-stable domain, the three methods agree well, and the overall mode-zero growth-rate trends resemble those of the superconducting MC, although the lower $K_p$ upper limit markedly compresses the viable operating region. In common with the superconducting case, the frequency-domain growth-rate distributions appear similar across all four HC detunings on this full-scan scale, and the growth rate at small $K_p$ first rises and then falls with increasing $K_i$, reaching values of order $10^3\,\mathrm{s^{-1}}$ at $K_i\sim10^{-2}$. In contrast, because the feedback-stable upper limit is far lower than in the superconducting case and precludes stabilizing mode zero at high $K_p$, viable operating points are restricted to two regions: above the upper branches of the $71\,\mathrm{s^{-1}}$ contours at larger $K_i$, and in a narrow band near $K_i=0$. Because the shape of the low-$K_i$ stability boundary and its dependence on HC detuning cannot be resolved on this scale, a finer gain scan is carried out below.

\subsubsection{Mode-zero stability at low integral gain}
\label{sec:half-nc-low-ki}

To resolve the shape and HC-detuning dependence of the low-\(K_i\) stability boundary, we perform a finer gain scan over \(0\leq K_p\leq2.4\) and \(0\leq K_i\leq4\times10^{-4}\), as shown in Fig.~\ref{fig:half-nc-low-ki}. At an HC detuning of \(300\,\mathrm{kHz}\), all three methods yield similar, smooth stability boundaries, below which mode zero remains stable.

Compared with the \(300\,\mathrm{kHz}\) case, at HC detunings of \(60\), \(55\), and \(50\,\mathrm{kHz}\), the Lebedev formulation and macroparticle tracking agree closely and both show a localized growth-rate enhancement, producing a dip in the stability boundary toward smaller \(K_i\). At \(60\,\mathrm{kHz}\), the dip approaches \(K_i=0\) near \(K_p=1\). At \(55\,\mathrm{kHz}\), the dip shifts toward smaller \(K_p\) and crosses \(K_i=0\) at two points, so mode-zero instability occurs within the intervening \(K_p\) interval even with purely proportional feedback. This unstable interval widens further at \(50\,\mathrm{kHz}\). This local sensitivity to HC detuning contrasts with the weak dependence found for the superconducting MC.

The rigid-bunch model fails to reproduce this localized instability. Because its stability boundaries remain smooth as the HC detuning decreases, the model overestimates the stable region in the affected gain ranges. This discrepancy suggests that intrabunch dynamics, neglected in the rigid-bunch approximation, play a role.

\subsubsection{Dipole--quadrupole mode-coupling instability}
\label{sec:half-nc-dq-coupling}
\begin{figure}[!b]
  \centering  
  \includegraphics[width=0.95\columnwidth]{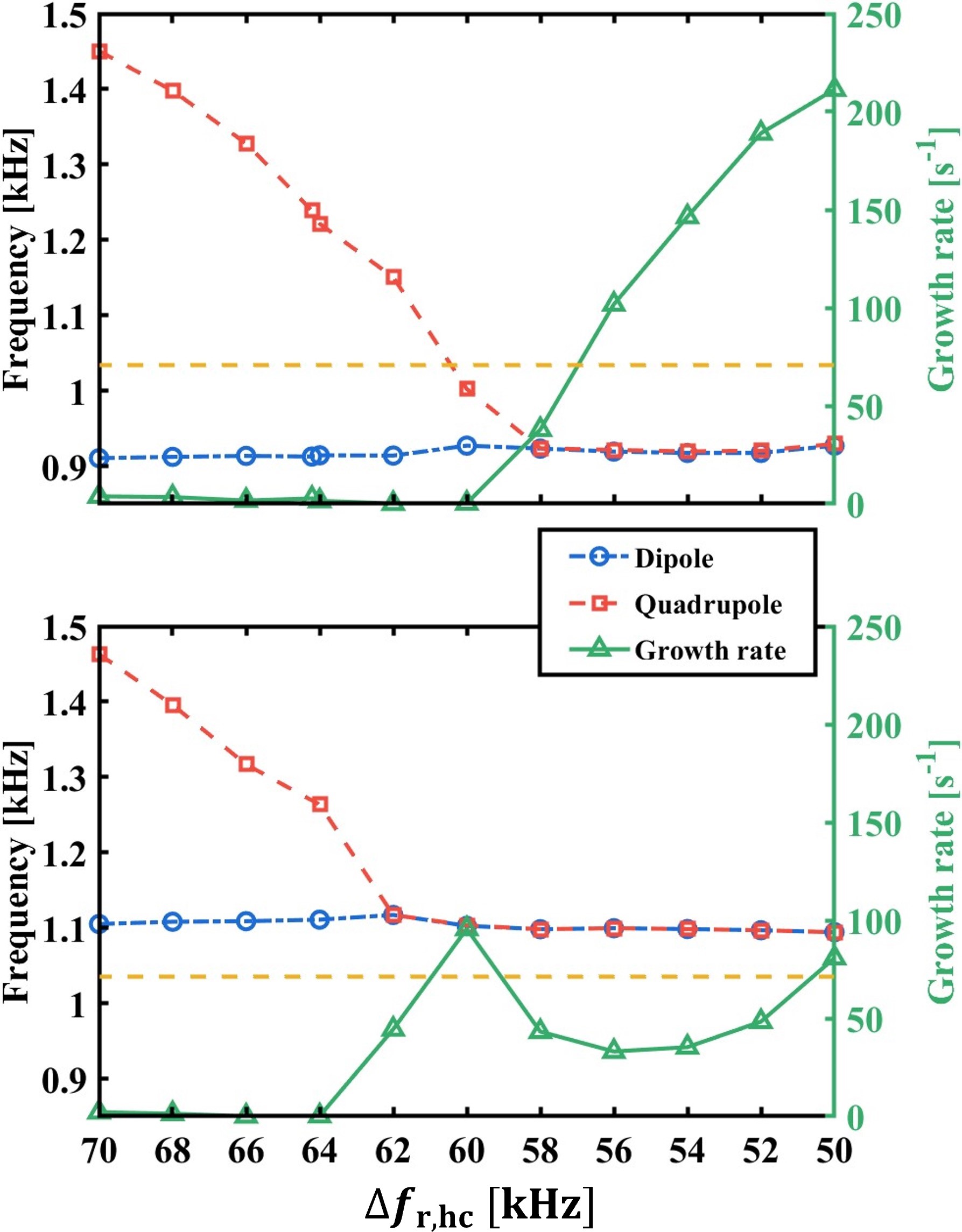}
  \caption{Frequencies and mode-zero growth rate from tracking versus HC detuning for the HALF normal-conducting MCs at $350\,\mathrm{mA}$, $\varphi=0$, and $K_i=5\times10^{-5}$. Top and bottom panels show $K_p=0.4$ and $1$. Blue circles and red squares give bunch-centroid and rms-length frequencies (left axis); green triangles give the growth rate (right axis). The dashed line marks the $71\,\mathrm{s^{-1}}$ radiation-damping rate.}
  \label{fig:half-nc-dq-coalescence}
\end{figure}

To test whether dipole--quadrupole coupling drives the localized low-\(K_i\) instability, we select the two representative settings marked in Fig.~\ref{fig:half-nc-low-ki} (\(K_p=0.4\) and \(1\) at \(K_i=5\times10^{-5}\)) and vary the HC detuning from \(70\) to \(50\,\mathrm{kHz}\). Figure~\ref{fig:half-nc-dq-coalescence} shows the dipole and quadrupole oscillation frequencies together with the mode-zero growth rates obtained from macroparticle tracking. As the HC detuning decreases, the quadrupole frequency falls and merges with the nearly constant dipole frequency at both gain settings, pointing to dipole--quadrupole coupling~\cite{Bosch2001Robinson}.

The growth rates at the two settings, however, evolve differently. At \(K_p=0.4\), the growth rate rises above the \(71\,\mathrm{s^{-1}}\) radiation-damping threshold near \(61\text{--}62\,\mathrm{kHz}\) and increases monotonically to \(\sim200\,\mathrm{s^{-1}}\) at \(50\,\mathrm{kHz}\). At \(K_p=1\), it peaks near \(60\,\mathrm{kHz}\) (\(\sim100\,\mathrm{s^{-1}}\)), falls below the threshold near \(55\,\mathrm{kHz}\), and slightly exceeds it again at \(50\,\mathrm{kHz}\) (\(\sim80\,\mathrm{s^{-1}}\)). Frequency merging alone therefore does not explain the contrasting growth-rate behavior.

\begin{figure}[!b]
  \centering  
  \includegraphics[width=0.9\columnwidth]{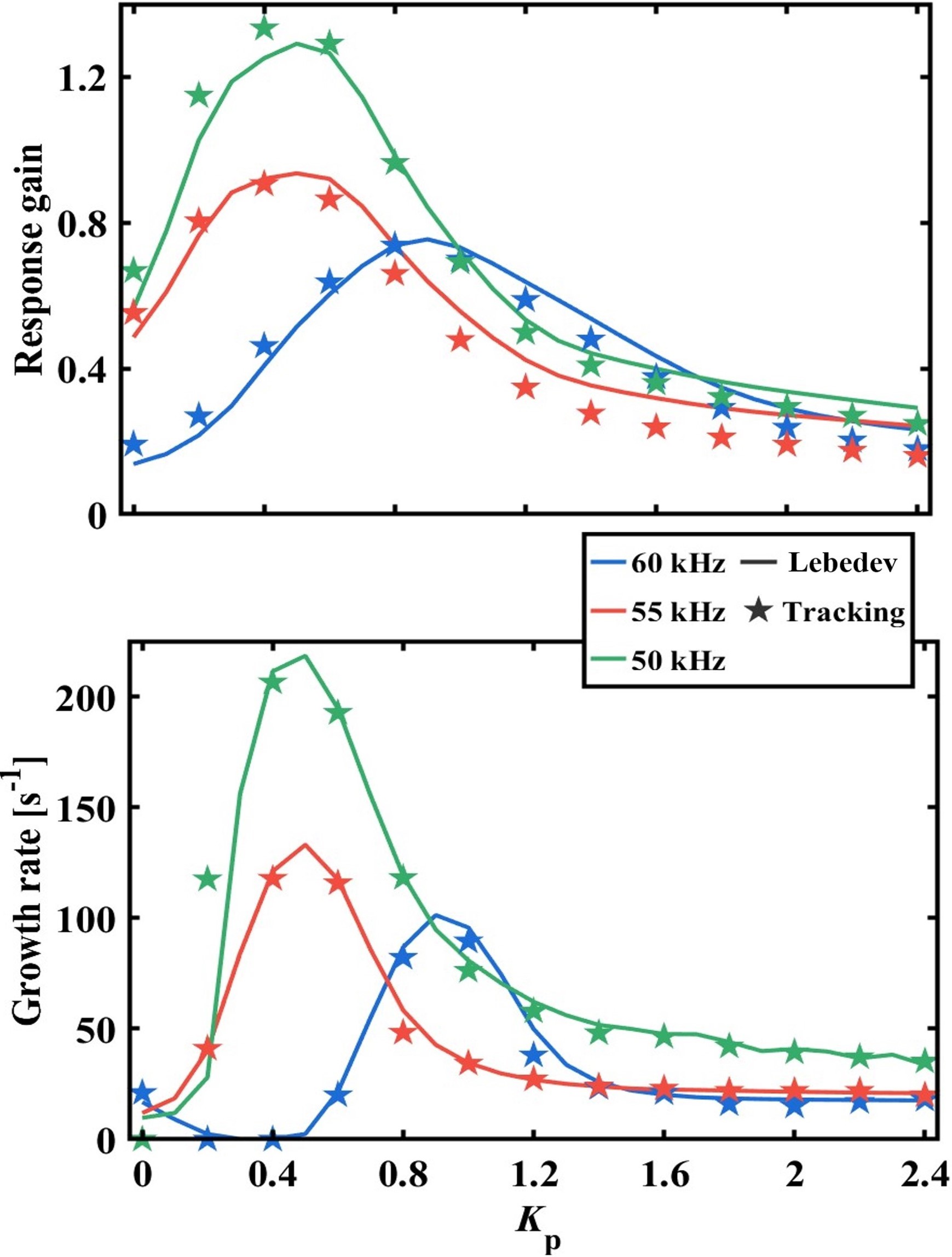}
  \caption{Response gain $G_{Q\leftarrow D}$ (top) and mode-zero growth rate (bottom) versus $K_p$ for the HALF normal-conducting MC configuration at $350\,\mathrm{mA}$, $\varphi=0$, and $K_i=5\times10^{-5}$. In both panels, solid curves denote Lebedev model calculations and stars denote macroparticle tracking results. Blue, red, and green curves and symbols correspond to HC detunings of $60$, $55$, and $50\,\mathrm{kHz}$, respectively.}
  \label{fig:half-nc-dq-response}
\end{figure}

To understand this contrast and the shift of the localized stability-boundary dip reported above, we examine the dipole-to-quadrupole response. The response gain \(G_{Q\leftarrow D}\) (defined in Appendix~\ref{app:dq-response}) quantifies the quadrupole excitation induced by a dipole perturbation. Figure~\ref{fig:half-nc-dq-response} compares \(G_{Q\leftarrow D}\) and the mode-zero growth rate versus \(K_p\) at \(K_i=5\times10^{-5}\) for HC detunings of \(60\), \(55\), and \(50\,\mathrm{kHz}\), with the Lebedev and tracking results in close agreement. Decreasing the detuning from \(60\) to \(55\,\mathrm{kHz}\) shifts both peaks from \(K_p\simeq0.9\) to \(0.5\), bringing \(K_p=0.4\) closer to the peak while moving \(K_p=1\) away; this accounts for the opposite growth-rate trends at the two settings. At \(50\,\mathrm{kHz}\), the response peak strengthens substantially with little further shift, sharply increasing the growth rate at \(K_p=0.4\) while only slightly raising it at \(K_p=1\). These changes in the response peak directly explain the leftward shift and deepening of the stability-boundary dip at lower HC detunings. Together, these results identify dipole--quadrupole coupling as the origin of the localized instability.

\begin{figure*}[t]
  \centering  \includegraphics[width=0.82\textwidth]{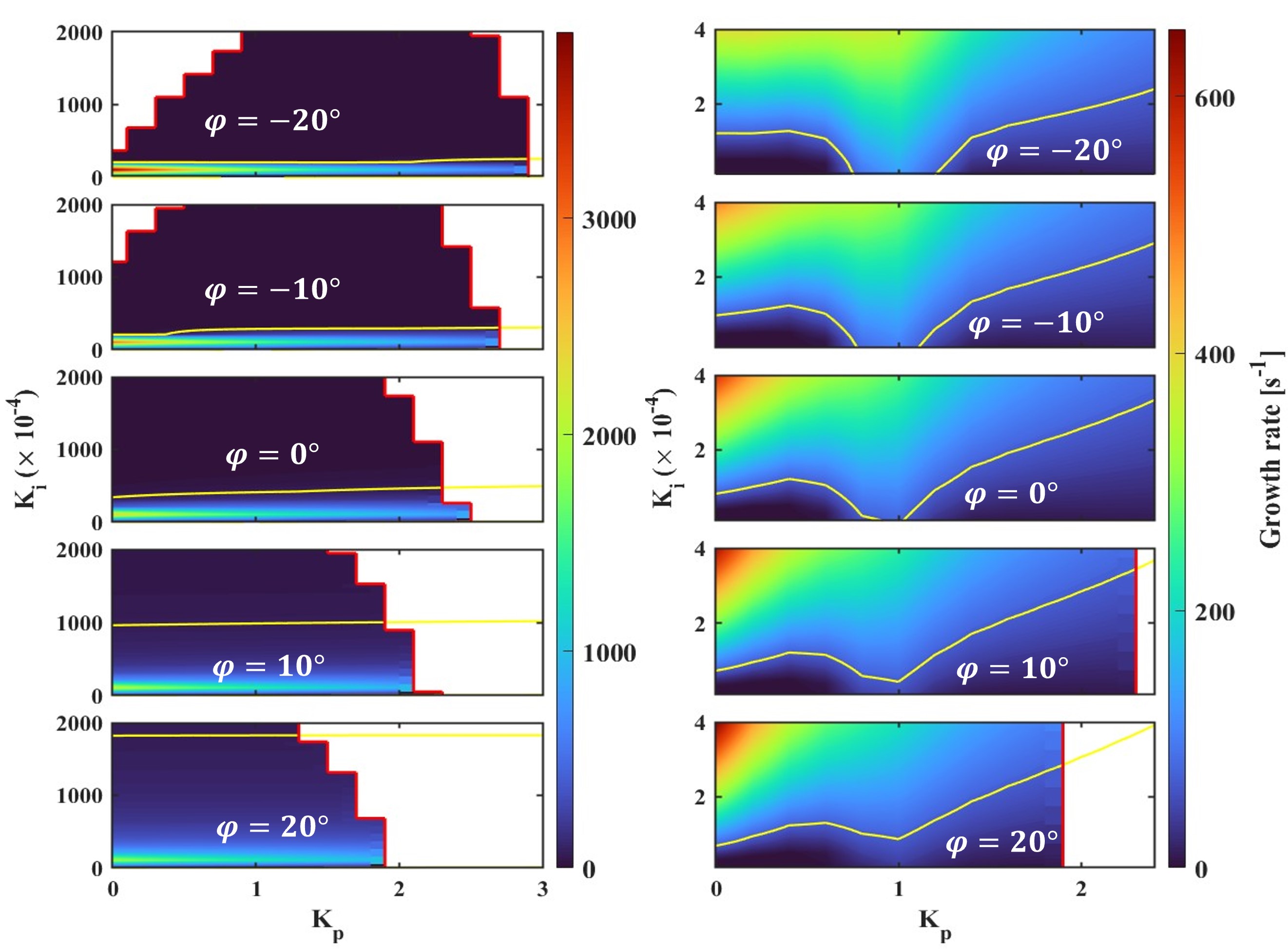}
  \caption{Mode-zero growth-rate maps from the Lebedev formulation for the HALF normal-conducting MC configuration at $350\,\mathrm{mA}$ with an HC detuning of $60\,\mathrm{kHz}$. Left and right columns show the full-range ($0\leq K_p\leq 3$, $0\leq K_i\leq 0.2$) and low-$K_i$ ($0\leq K_p\leq 2.4$, $0\leq K_i\leq 4\times10^{-4}$) scans, respectively. Top to bottom: residual loop-phase offsets of $-20^\circ$, $-10^\circ$, $0^\circ$, $10^\circ$, and $20^\circ$. Yellow contours mark the radiation-damping rate of $71\,\mathrm{s^{-1}}$, red curves denote the Nyquist feedback-loop stability boundaries, and white regions indicate loop-unstable settings.}
  \label{fig:half-nc-phase}
\end{figure*}

\subsubsection{Impact of the residual loop-phase offset}
\label{sec:half-nc-phase}
We next evaluate how a residual loop-phase offset \(\varphi\) affects mode-zero stability at the same beam current (\(350\,\mathrm{mA}\)) and HC detuning (\(60\,\mathrm{kHz}\)) as in Fig.~\ref{fig:half-sc-phase}. Figure~\ref{fig:half-nc-phase} shows the resulting Lebedev mode-zero growth-rate maps for \(\varphi\) from \(-20^\circ\) to \(20^\circ\) in \(10^\circ\) steps, covering both a full-range scan (\(0\leq K_p\leq 3\), \(0\leq K_i\leq 0.2\)) and a fine low-\(K_i\) scan (\(0\leq K_p\leq 2.4\), \(0\leq K_i\leq 4\times 10^{-4}\)).

On the full-scan scale in the left column of Fig.~\ref{fig:half-nc-phase}, the overall stability behavior is similar to that of the superconducting MC, although the feedback-stable \(K_p\) range is much narrower. Positive \(\varphi\) enlarges the feedback-loop unstable region at large \(K_p\), whereas negative \(\varphi\) creates a growing loop-unstable region at small \(K_p\) and large \(K_i\). Within the feedback-stable region, positive \(\varphi\) enlarges the mode-zero unstable region, whereas moderately negative \(\varphi\) shrinks it.

In the fine low-\(K_i\) scan in the right column of Fig.~\ref{fig:half-nc-phase}, however, the mode-zero unstable region shows the opposite dependence on \(\varphi\). Negative \(\varphi\) enlarges this unstable region by deepening the localized dip so that it reaches \(K_i = 0\) even at \(60\,\mathrm{kHz}\) HC detuning, whereas positive \(\varphi\) shrinks it by suppressing the dip, though at the cost of a narrower feedback-stable \(K_p\) range. This reversal occurs because the low-\(K_i\) instability is governed by dipole--quadrupole coupling rather than the dipole-dominated mode-zero instability at larger \(K_i\); the phase rotation \(e^{-\mathrm{i}\varphi}\) in Eq.~\eqref{eq:llrf-effective-feedback} therefore modifies the closed-loop MC impedance and affects the two regimes differently.

Overall, as in the superconducting MC, a moderately negative \(\varphi\) shrinks the broad mode-zero unstable region at larger \(K_i\), though constrained by the Nyquist limit at small \(K_p\) and large \(K_i\), whereas it enlarges the unstable region in the low-\(K_i\) regime governed by dipole--quadrupole coupling. PI gain selection and any intentional phase adjustment must therefore be tailored to the chosen operating region while preserving both feedback-loop and mode-zero stability over the expected range of \(\varphi\).

\subsection{Discussion}
\label{sec:discussion}

\subsubsection{Comparison of computational methods}
\label{sec:disc-methods}

The three methods differ in physical completeness and computational cost. The rigid-bunch model provides the fastest screening and reproduces the overall superconducting-MC stability boundaries across all tested currents and HC detunings. However, it loses accuracy when synchrotron-frequency spread or coupling to higher-order intrabunch modes becomes significant. This causes only a minor deviation at $50\,\mathrm{kHz}$ for the superconducting MC in Fig.~\ref{fig:half-sc-threshold-detuning}, but misses the low-$K_i$ dipole--quadrupole instability in the normal-conducting MCs, locally overestimating the stable region in Fig.~\ref{fig:half-nc-low-ki}.

The Lebedev formulation bridges this gap within linearized Vlasov theory while remaining fast enough for dense two-dimensional gain scans. It retains azimuthal harmonics to capture intrabunch dynamics and agrees well with tracking across both MC configurations. For double-well equilibria, phase-space partitioning is needed to account for particles confined to the secondary well, further improving the quantitative accuracy of the predicted growth rates (see Appendix~\ref{app:lebedev}). Like the rigid-bunch model, however, it solves only for beam modes and requires Nyquist analysis to exclude loop-unstable gains.

Macroparticle tracking provides a time-domain benchmark that tests both beam and feedback-loop stability while retaining nonlinear and transient dynamics. Although dense multi-turn scans are costly and require careful fitting near threshold, tracking is essential for verifying the frequency-domain and Nyquist boundaries. Combining Nyquist screening and Lebedev mapping with targeted tracking verification therefore offers a practical workflow for multi-rf rings.

\subsubsection{PI gain selection and stability constraints for HALF}
\label{sec:disc-half-gains}
\begin{figure}[t]
  \centering
  \includegraphics[width=0.88\columnwidth]{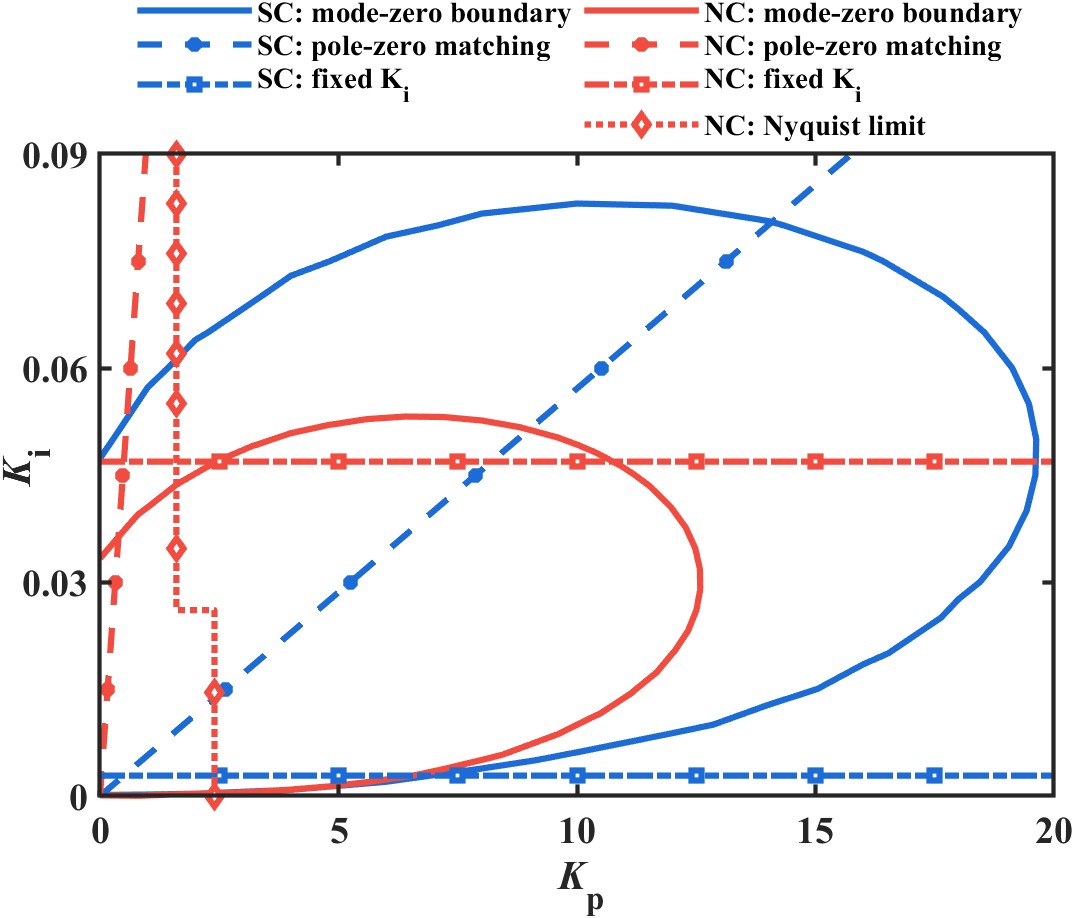}
  \caption{Stability boundaries and PI tuning paths for HALF at $350\,\mathrm{mA}$, $\varphi=0$, and an HC detuning of $60\,\mathrm{kHz}$, with blue and red denoting the superconducting and normal-conducting MC configurations. Solid curves show the $71\,\mathrm{s^{-1}}$ growth-rate contours from the Lebedev formulation, while dashed and dash-dotted lines indicate pole--zero matching, $K_i=K_p\omega_{1/2}T_s$, and fixed integral gain, $K_i=0.5\omega_{1/2}T_s$. The red dotted staircase marks the normal-conducting Nyquist limit, with the feedback-stable domain to the left.}
  \label{fig:half-pi-gain-sensitivity}
\end{figure}

We evaluate two representative PI tuning schemes against the feedback-loop and mode-zero beam-stability constraints: pole--zero matching and fixed normalized integral gain. Both normalize $K_i$ to $\omega_{1/2}T_s$, where $\omega_{1/2}=\omega_{r,\mathrm{mc}}/(2Q_{L,\mathrm{mc}})$ is the loaded angular half-bandwidth of the MC and $T_s\simeq0.40\,\mu\mathrm{s}$ is the feedback update period, but differ in whether $K_i$ varies with $K_p$. Pole--zero matching aligns the PI controller zero with the nominal cavity pole, leaving $K_p$ as the free parameter~\cite{Thoeng2015ARIEL}. Without detuning, the cavity pole lies at $s=-\omega_{1/2}$, whereas in the continuous-time approximation the digital PI controller zero is at $s=-K_i/(K_pT_s)$; equating the two gives $K_i=K_p\omega_{1/2}T_s$. The second scheme fixes the normalized integral gain at $K_i/(\omega_{1/2}T_s)=0.5$ and varies only $K_p$~\cite{LLRFPrivateCommunication}.
Figure~\ref{fig:half-pi-gain-sensitivity} compares the stability boundaries and tuning paths for both MC configurations at $350\,\mathrm{mA}$, $\varphi=0$, and an HC detuning of $60\,\mathrm{kHz}$.

For the superconducting MC, the pole--zero matching line, $K_i\simeq5.712\times10^{-3}K_p$, crosses the upper branch of the stability boundary at $K_p\simeq14$, whereas the fixed-integral-gain line, $K_i\simeq2.856\times10^{-3}$, crosses the lower branch at $K_p\simeq7$; both paths must pass through the mode-zero unstable region before reaching stability at higher $K_p$. For the normal-conducting MCs, gain selection is further constrained by the much tighter Nyquist limit. Within this feedback-stable domain, the pole--zero matching line, $K_i\simeq9.376\times10^{-2}K_p$, exits the unstable region through its upper branch at $K_p\simeq0.4$ and remains above it thereafter, whereas the fixed-integral-gain line, $K_i\simeq4.688\times10^{-2}$, stays above the unstable region up to the Nyquist limit at $K_p\simeq1.6$.

These two tuning schemes represent specific one-dimensional paths in the $K_p$--$K_i$ plane; once the mode-zero and Nyquist stability boundaries are mapped, $K_p$ and $K_i$ can be chosen independently within the joint stable region. In practice, selecting an operating point within this region must also balance cavity-field regulation, feedback stability margins, noise suppression, and nonlinearities beyond linearized theory. If the gains required for cavity regulation leave insufficient beam damping, dedicated mode-zero feedback can supply the extra margin, as demonstrated at MAX~IV~\cite{McGinnis2019ModeZero}. Decoupling the two tasks in this way relaxes the trade-off between field regulation and beam stability and expands the usable PI gain range.

\subsubsection{Impact of feedback loop delay}
\label{sec:disc-delay}

Throughout this study, the total feedback-loop delay is fixed at approximately \(2\,\mu\mathrm{s}\). For mode zero (\(\mu=0\)), the relevant synchrotron sidebands lie at \(\Delta\omega=\pm\Omega\) (around \(1\,\mathrm{kHz}\)), so \(|\Omega|T_d\ll 1\) for typical microsecond-scale delays. Consequently, the loop delay introduces a negligible phase shift in Eq.~\eqref{eq:llrf-effective-feedback} at the mode-zero sidebands and has virtually no direct effect on the mode-zero stability boundaries within the feedback-stable domain; its primary impact on mode-zero operation is indirect, tightening the Nyquist limit on \(K_p\) as observed for the normal-conducting MCs. By contrast, for nonzero coupled-bunch modes (\(\mu\neq0\)), the sideband offsets \(\mu\omega_0\) reach the megahertz range, where \(\mu\omega_0 T_d\) can be of order unity or \(\pi\); in that regime, the loop delay strongly reshapes the closed-loop MC impedance and can significantly affect nonzero-mode stability~\cite{STCFRootSearch}.

\subsubsection{Extension to separate amplitude and phase feedback}
\label{sec:disc-ampm}
The closed-loop cavity impedance model proposed in this paper is developed for digital I/Q PI feedback. Since the I and Q channels are equivalent, they share the same PI gains, reducing the controller to a single complex transfer function and keeping the closed-loop MC response as a scalar impedance with uncoupled upper and lower rf sidebands.

A few light-source facilities, such as ALS~\cite{Du2019ALSLLRF}, KEK-PF~\cite{Naito2024KEKPF}, and SLS~2.0~\cite{Konig2026SLS2RF}, instead use separate amplitude and phase PI loops, whose gains are generally unequal. Such asymmetry couples the upper and lower sidebands and makes a scalar impedance insufficient. Nevertheless, once the corresponding closed-loop MC impedance model is constructed, the two frequency-domain methods introduced above can still be applied to beam-instability analysis. One possible approach is to replace the scalar impedance with a matrix formulation. Around a steady-state operating point, small-signal amplitude and phase perturbations of the cavity field couple via detuning and beam loading, as described by Pedersen's model~\cite{Pedersen1975BeamLoading}. Combining these linearized complex-envelope relations with the transfer functions yields a \(2\times2\) closed-loop response matrix relating beam-current and MC-voltage perturbations. Feedback-loop stability then follows from applying the multivariable Nyquist criterion to the open-loop transfer matrix~\cite{MacFarlane1977Nyquist}. For time-domain verification, tracking simulations are simpler: two separate PI controllers can be used for amplitude and phase feedback. Such controllers can be readily implemented in STABLE, and other codes such as mbtrack2~\cite{mbtrack2IPAC2021} can also be used. The detailed implementation is left for future work and will be reported elsewhere.

\section{Conclusion}
\label{sec:conclusion}
We have demonstrated that the closed-loop MC impedance can independently drive mode-zero instability in double-rf storage rings with digital I/Q PI feedback. To investigate this instability, we have developed a self-consistent beam--cavity--LLRF framework that incorporates the same digital PI feedback model into a rigid-bunch dispersion relation, a phase-space-partitioned Lebedev formulation for double-well equilibria, and macroparticle tracking, complemented by a Nyquist analysis of feedback-loop stability.

For HALF, the closed-loop impedance of both the superconducting and normal-conducting MCs produces a broad mode-zero unstable region in the $(K_p,K_i)$ plane, yet yields distinct usable stable domains. For the superconducting MC with zero residual loop-phase offset, the usable stable domain remains connected outside an approximately semi-elliptical mode-zero unstable region.
For the normal-conducting MCs, a tighter feedback-loop limit on $K_p$, together with the mode-zero instability, leaves two separate stable regions at low and high $K_i$ under weak bunch lengthening; under sufficiently strong bunch lengthening, a localized instability driven by dipole--quadrupole mode coupling further splits the low-$K_i$ region into two, leaving three disconnected stable regions.
Capturing this localized instability requires the Lebedev formulation rather than the rigid-bunch model, with phase-space partitioning improving the growth-rate accuracy in the double-well regime.

Furthermore, increasing the beam current expands the mode-zero unstable region, eroding the usable stable domain. Nonzero residual loop-phase offsets expand the feedback-loop unstable region and have opposite effects on the two beam-unstable regimes: a moderately negative offset shrinks the broad mode-zero unstable region in both configurations, while enlarging the localized dipole--quadrupole unstable region at low $K_i$ for the normal-conducting MCs. Together, these sensitivities underscore the need to map the full two-dimensional $(K_p,K_i)$ gain plane.

These findings establish that the closed-loop MC impedance must be evaluated alongside the passive HC impedance in double-rf storage rings. They also deepen our understanding of mode-zero instabilities and provide practical guidance for PI-gain selection in modern synchrotron light sources.

\section*{Acknowledgements}
The author Tianlong He would like to thank Pengda Gu (Diamond Light Source), Zheqiao Geng (Paul Scherrer Institute), Yubin Zhao (Shanghai Synchrotron Radiation Facility), and Qunyao Wang (Institute of High Energy Physics) for very helpful discussions on LLRF PI control. This work was supported by the National Natural Science Foundation of China (Grant Nos. 12622516 and 12375324).

\section*{Data Availability}
The data are not publicly available. The data are available from the authors upon reasonable request.

\appendix

\section{Phase-space partitioning in the Lebedev formulation}
\label{app:lebedev}
This appendix describes the numerical implementation of the phase-space partitioning introduced in Sec.~\ref{sec:lebedev}. All three regions share the Hamiltonian \(H_0=\alpha_c\delta^2/2+\Phi_0(z)\) and a common energy reference, where \(\Phi_0(z)\) is the self-consistent longitudinal potential including equilibrium beam-induced fields, \(\delta=\Delta E/E_0\), and \(z=c\tau\). Their equilibrium densities satisfy
\begin{equation}
  \begin{gathered}
    \Psi_{0,a}(J_a)
    =
    A\exp\!\left[
      -\frac{H_{0,a}(J_a)}{\alpha_c\sigma_\delta^2}
    \right],
    \\
    2\pi\sum_a\int_{\mathcal D_a}
    \Psi_{0,a}(J_a)\,dJ_a=1.
  \end{gathered}
  \label{eq:lebedev-family-normalization}
\end{equation}
Here, \(H_{0,a}(J_a)\) is \(H_0\) expressed in the action coordinate of region \(a\), \(\sigma_\delta\) is the equilibrium rms relative energy spread, and \(A\) is the global normalization constant.

For an orbit with Hamiltonian value \(H\) in region \(a\), the turning points \(z_{a,\pm}(H)\) satisfy \(\Phi_0(z)=H\) and bound a connected allowed interval with \(\Phi_0(z)\leq H\). The action is
\begin{equation}
  J_a(H)=\frac{1}{\pi}
  \int_{z_{a,-}(H)}^{z_{a,+}(H)}
  \sqrt{\frac{2[H-\Phi_0(z)]}{\alpha_c}}\,dz.
  \label{eq:app-partition-action}
\end{equation}
The interval lies within the respective well for Head and Tail and spans both wells for Outer. The synchrotron angular frequency is \(\omega_{s,a}(H)\equiv\omega_{s,a}(J_a(H))=2\pi/T_a(H)\), where \(T_a(H)\) is the full oscillation period.

We define \(\phi_a=2\pi t_a/T_a(H)\), where \(t_a\) is the elapsed time from a turning point, and sample \(\phi_a\) uniformly to evaluate Eq.~\eqref{eq:lebedev-orbit-coupling}. This convention makes \(\zeta_a(J_a,\phi_a)\) even in \(\phi_a\), yielding \(H^{(a)}_{-m,p}=H^{(a)}_{m,p}\) and allowing positive and negative azimuthal harmonics to be combined in Eq.~\eqref{eq:lebedev-response}.

Using \(\omega_{s,a}=c\,dH/dJ_a\), we express the normalization and response integrals in terms of \(H\):
\begin{equation}
  \begin{aligned}
    dJ_a
      &=\frac{c}{\omega_{s,a}(H)}\,dH,\\
    \frac{\partial\Psi_{0,a}}{\partial J_a}\,dJ_a
      &=-\frac{\Psi_{0,a}(J_a(H))}
      {\alpha_c\sigma_\delta^2}\,dH.
  \end{aligned}
  \label{eq:app-partition-energy-measure}
\end{equation}
The common normalization constant is evaluated over the retained energy intervals \(\mathcal{I}_a\):
\begin{equation}
  A^{-1}
  =
  2\pi\sum_a\int_{\mathcal{I}_a}
  \frac{c\,e^{-H/(\alpha_c\sigma_\delta^2)}}
       {\omega_{s,a}(H)}\,dH.
  \label{eq:app-partition-normalization}
\end{equation}
The Jacobian \(c/\omega_{s,a}\) is retained in the normalization integral, whereas it cancels the factor \(\omega_{s,a}/c\) in \(\partial\Psi_{0,a}/\partial J_a\) when evaluating the response. Retaining this Jacobian together with the common constant \(A\) in Eq.~\eqref{eq:app-partition-normalization} automatically preserves the relative population of each region.

Each region is integrated separately. A narrow interval around the internal barrier energy \(H_{\mathrm{b}}\) is excluded to avoid the divergence of the oscillation period at the separatrix, and the upper energy limit for Outer is set below the rf-bucket escape threshold \(H_{\mathrm{esc}}\). The same cutoffs are applied to both the normalization and response integrals.

\begin{figure}[!htbp]
  \centering
  \includegraphics[width=0.9\columnwidth]{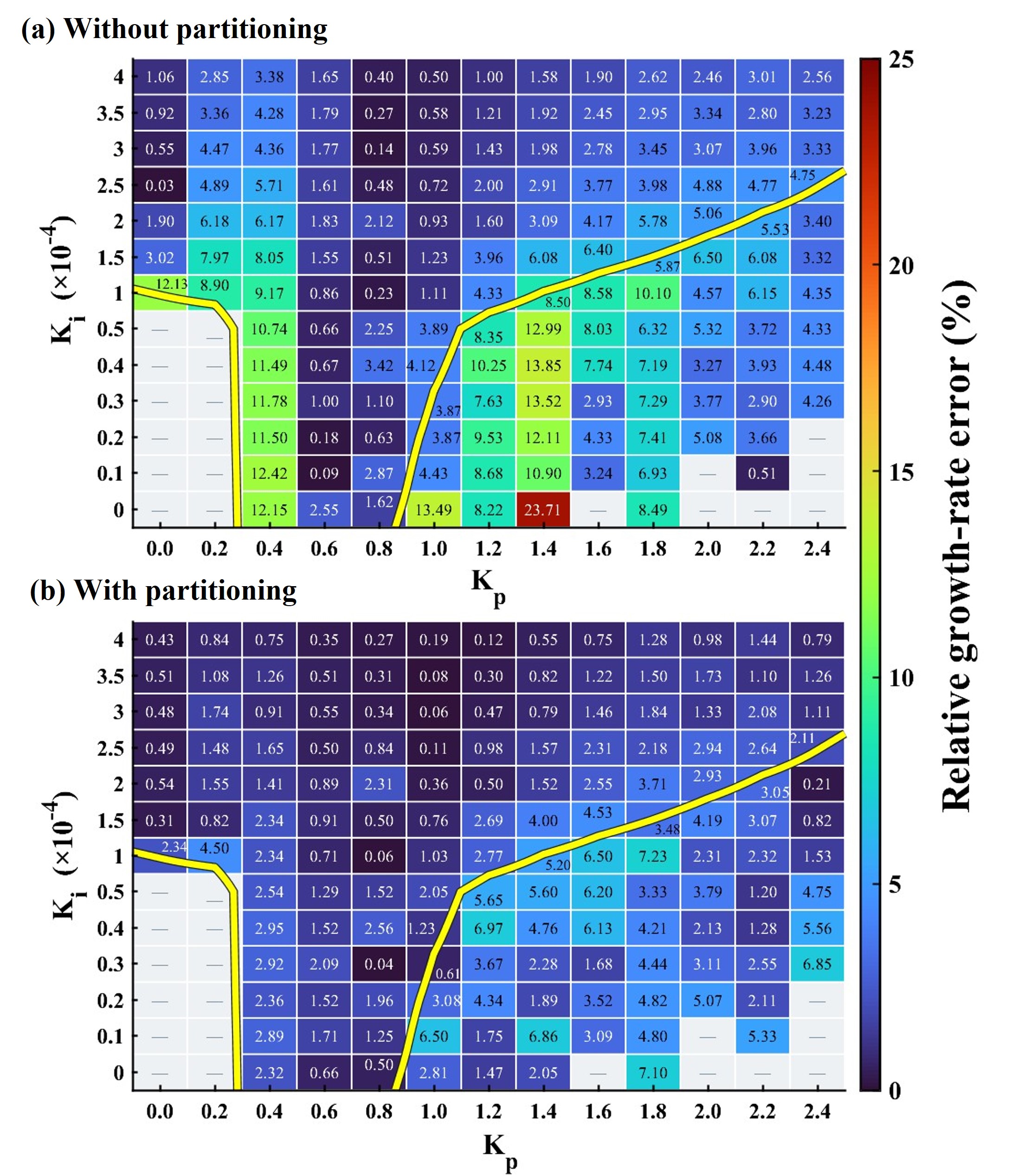}
  \caption{Relative growth-rate error (\%) of the Lebedev formulation relative to macroparticle tracking for the HALF normal-conducting MCs at \(350\,\mathrm{mA}\), \(\varphi=0\), and \(50\,\mathrm{kHz}\) HC detuning: (a) without and (b) with phase-space partitioning. Yellow curves mark the \(71\,\mathrm{s^{-1}}\) radiation-damping threshold from tracking; gray cells with dashes denote tracking-stable points excluded from the comparison.}
  \label{fig:lebedev-partition-comparison}
\end{figure}

Figure~\ref{fig:lebedev-partition-comparison} compares the growth-rate errors of the unpartitioned and partitioned Lebedev formulations relative to macroparticle tracking at an HC detuning of \(50\,\mathrm{kHz}\) and \(m_{\max}=10\).
In both cases, the Lebedev model reproduces the localized low-\(K_i\) stability-boundary dip driven by dipole--quadrupole mode coupling. Without partitioning, as shown in Fig.~\ref{fig:lebedev-partition-comparison}(a), only orbits enclosing the global potential minimum are retained below the internal barrier \(H_{\mathrm{b}}\), omitting the normalization and response contributions from particles confined to the secondary well.
This omission causes noticeably larger errors against tracking, particularly at low \(K_i\), where the discrepancy frequently exceeds \(10\%\) and peaks at \(23.71\%\) at \((K_p,K_i)=(1.4,0)\).
With phase-space partitioning, as shown in Fig.~\ref{fig:lebedev-partition-comparison}(b), the error drops markedly across the scanned gain plane, peaking at \(7.23\%\) at \((K_p,K_i)=(1.8,1.0\times10^{-4})\) and staying mostly below \(2\%\) at larger \(K_i\). These results demonstrate that phase-space partitioning is required for quantitatively accurate growth-rate predictions in the double-well regime.

\section{Extraction of growth rates and frequencies from tracking results}
\label{app:tracking-analysis} 
This appendix describes the extraction of coupled-bunch mode-zero
growth rates and oscillation frequencies from tracking data.

The longitudinal centroid \(\langle\tau\rangle_b\) and rms length
\(\sigma_{\tau,b}\) of each bunch \(b\) are recorded every 10 turns.
Averaging over all \(M\) bunches in the uniform fill isolates
coupled-bunch mode zero via the observables
\begin{equation}
  \begin{aligned}
    D(t)&=\frac{1}{M}\sum_{b=1}^{M}\langle\tau\rangle_b(t),\\
    Q(t)&=\frac{1}{M}\sum_{b=1}^{M}\sigma_{\tau,b}(t),
  \end{aligned}
  \label{eq:tracking-dq-observables}
\end{equation}
which characterize collective dipole (centroid) and quadrupole
(bunch-length) oscillations, respectively.
The time coordinate is \(t=nT_0\), where \(n\) is the turn number
and \(T_0\) is the revolution period.

The radiation-damping time is artificially adjusted in tracking
to facilitate equilibrium generation and growth-rate extraction.
A short damping time is first applied to accelerate relaxation
toward equilibrium.
Near the end of this stage, the reference centroid
\(D_{\mathrm{eq}}\) is obtained by averaging \(D(t)\) over a
stationary interval.
The damping time is then increased, thereby reducing the artificial
damping rate so that unstable oscillations can grow sufficiently for
reliable fitting.
During subsequent tracking, the centroid displacement is monitored
at each recording step; to reduce computational cost, tracking at
the current scan point is terminated once
\(\lvert D(t)-D_{\mathrm{eq}}\rvert>50\,\mathrm{ps}\).

We select fitting intervals with well-resolved, small-amplitude
oscillations in the linear growth regime, excluding initial
transients and nonlinear saturation.
Using initial frequency estimates from Fourier analysis,
we fit the two signals independently to
\begin{equation}
  \begin{aligned}
    y_a(t)={}&A_a e^{g_a s}\cos(2\pi f_a s+\psi_a)
              +c_{0,a}+c_{1,a}s,\\
    &s=t-t_{\mathrm{start}},\qquad a\in\{D,Q\}.
  \end{aligned}
  \label{eq:tracking-exponential-fit}
\end{equation}
Here, \(y_D=D\), \(y_Q=Q\), and \(t_{\mathrm{start}}\) is the
start of the fitting interval.
The parameters \(g_a\) and \(f_a\) denote the net amplitude
growth rate and oscillation frequency, respectively, with
\(g_a>0\) indicating net growth.
The baseline terms \(c_{0,a}\) and \(c_{1,a}s\) account for a
constant offset and a linear drift.
The fits use variable projection~\cite{Golub1973VariableProjection}: for each trial pair
\((g_a,f_a)\), the remaining coefficients are determined by
linear least squares in an equivalent sine--cosine representation,
leaving only \(g_a\) and \(f_a\) to nonlinear optimization.

In addition to the independent fits, we perform a joint fit in which
\(D(t)\) and \(Q(t)\) are fitted over the same interval with a
shared net growth rate and oscillation frequency, but separate
amplitudes, phases, and baselines.
Reliability is assessed by comparing the joint-fit parameters
against those from the independent fits, examining the residuals,
and checking parameter stability across fitting intervals.
Joint fits that pass these checks provide supporting time-domain
evidence for dipole--quadrupole coupling.

Both the independent and joint fits yield net growth rates that
include radiation damping.
To remove this damping contribution, the reported tracking growth
rates are obtained by adding \(1/\tau_z\) to the fitted values,
where \(\tau_z\) is the radiation-damping time used during the
fitting interval.

\section{Calculation of the dipole-to-quadrupole response}
\label{app:dq-response}

We calculate the quadrupole response to a dipole perturbation
using the Lebedev formulation and macroparticle tracking
as a diagnostic of dipole--quadrupole coupling.
The Lebedev calculation extends the framework used in the
main text~\cite{Alves2025Models}, retaining the same equilibrium,
phase-space partitioning, and impedance model.
Related studies of beam response are presented in
Ref.~\cite{Bosch2006DQResponse}.

For the Lebedev calculation, a small rigid longitudinal
displacement is projected onto the \(m=\pm1\) components
in each phase-space region:
\begin{equation}
  \delta\Psi_{\mathrm{in},a}
  =
  -\mathcal N_1 c\Delta\tau\,
  \mathcal P_1
  \left[
    \left.
    \frac{\partial\Psi_{0,a}}{\partial z}
    \right|_{\delta}
  \right].
  \label{eq:dq-initial-displacement}
\end{equation}
Here, \(a\) labels the phase-space regions,
\(\mathcal P_1\) retains the \(m=\pm1\) components, and
\(\mathcal N_1\) normalizes the initial centroid displacement
of the full bunch to \(\Delta\tau\).
Writing the initial perturbation as
\(\delta\Psi_{\mathrm{in},a}
=\sum_{m=\pm1}b_{a,m}(J_a)e^{\mathrm{i}m\phi_a}\),
a one-sided Laplace transform gives
\begin{equation}
  \mathbf B_0(\Omega)\widetilde{\mathbf Y}(\Omega)
  =
  \mathbf S_{\Delta\tau}(\Omega),
  \label{eq:dq-vlasov-source}
\end{equation}
with
\begin{equation}
  S_p(\Omega)
  =
  \mathrm{i}
  \sum_a\sum_{m=\pm1}
  \int_{\mathcal D_a}
  \frac{
    H_{m,p}^{(a)}(J_a)b_{a,m}(J_a)
  }{
    \Omega-m\omega_{s,a}(J_a)
  }\,dJ_a .
  \label{eq:dq-source-vector}
\end{equation}
The matrix \(\mathbf B_0\) is the Lebedev matrix for
\(\mu=0\) defined in the main text, and
\(\widetilde{\mathbf Y}\) is the spectral response vector.
Although the initial perturbation contains only \(m=\pm1\),
the self-consistent response retains all phase-space regions
and harmonics with \(1\leq |m|\leq m_{\max}\).

Since the initial quadrupole components vanish, the
frequency-domain perturbations for \(m=\pm2\) are
\begin{equation}
  \begin{aligned}
    &\widetilde f_{a,m}(J_a,\Omega)
    =
    -\frac{
      \mathrm{i}m\kappa\,\partial\Psi_{0,a}/\partial J_a
    }{
      \Omega-m\omega_{s,a}(J_a)
    }
    \\
    &\quad\times
    \sum_q
    \frac{
      Z_{\mathrm{tot}}(\omega_{q,0}+\Omega)
    }{
      \omega_{q,0}
    }
    H_{m,q}^{(a)*}(J_a)\widetilde Y_q(\Omega).
  \end{aligned}
  \label{eq:dq-quadrupole-components}
\end{equation}

A causal inverse Laplace transform yields
\(f_{a,\pm2}(J_a,t)\), from which we construct
\[
  \delta\Psi_a^{(2)}
  =
  \sum_{m=\pm2} f_{a,m}(J_a,t)e^{\mathrm{i}m\phi_a}.
\]
The quadrupole contribution to the linearized rms
bunch-length perturbation, expressed in time units, is
\begin{equation}
  \begin{aligned}
    \delta Q_2(t) ={}&
    \frac{1}{2c\sigma_{z,0}}
    \sum_a \int_{\mathcal D_a} dJ_a
    \int_0^{2\pi} d\phi_a
    \\
    &\times
    \left[\zeta_a^2-2\bar z_0\zeta_a\right]
    \delta\Psi_a^{(2)}(J_a,\phi_a,t).
  \end{aligned}
  \label{eq:dq-length-moment}
\end{equation}
Here, \(\bar z_0\) and \(\sigma_{z,0}\) are the equilibrium
centroid and rms bunch length of the full bunch in \(z\),
respectively.
The normalized response is
\[
  \mathcal R_{Q\leftarrow D}^{\mathrm{L}}(t)
  =
  \frac{\delta Q_2(t)}{\Delta\tau}.
\]
Numerical convergence is checked by varying the frequency
range, frequency spacing, and inverse-transform contour.

In macroparticle tracking, two branches start from identical
particle, cavity, and controller states.
Uniform longitudinal displacements \(+\Delta\tau\) and
\(-\Delta\tau\) are applied to every bunch, with particle
energies unchanged.
Using the mean within-bunch rms length \(Q(t)\) defined in
Eq.~\eqref{eq:tracking-dq-observables}, we evaluate the response
by a central difference:
\begin{equation}
  \mathcal R_{Q\leftarrow D}^{\mathrm{tr}}(t)
  =
  \frac{Q_+(t)-Q_-(t)}{2\Delta\tau}.
  \label{eq:dq-tracking-response}
\end{equation}
The signals \(Q_\pm(t)\) correspond to the positive- and
negative-displacement branches, respectively.
Both branches use identical random-number sequences to
reduce quantum-excitation noise in the difference.
We use \(\Delta\tau=0.1\,\mathrm{ps}\) and check linearity
by halving the displacement.

Taking \(t=0\) at the initial perturbation, we define the
response gain as the temporal rms of the normalized response
over \(0\leq t\leq T_{\mathrm{obs}}\):
\begin{equation}
  G_{Q\leftarrow D}
  =
  \left[
    \frac{1}{T_{\mathrm{obs}}}
    \int_0^{T_{\mathrm{obs}}}
    \left|\mathcal R_{Q\leftarrow D}(t)\right|^2\,dt
  \right]^{1/2},
  \label{eq:dq-response-strength}
\end{equation}
where \(T_{\mathrm{obs}}\simeq5\,\mathrm{ms}\).
The Lebedev and tracking gains are denoted by
\(G_{Q\leftarrow D}^{\mathrm{L}}\) and
\(G_{Q\leftarrow D}^{\mathrm{tr}}\), respectively.
Both methods use the same observation interval and sampling
times.
These dimensionless gains quantify the finite-time cross
response, incorporating the effects of mode coupling,
oscillation frequencies, and growth or damping.

\section{Nyquist criterion for feedback-loop stability determination}
\label{app:nyquist}

Increasing the PI gains reduces the amplitude and phase margins of the feedback loop and may even cause instability. Feedback-loop stability can be determined by applying the Nyquist criterion to the open-loop transfer function~\cite{Nyquist1932Regeneration}. For the main cavity with digital PI feedback, this function follows from Eq.~\eqref{eq:llrf-main-closed-impedance} as
\begin{equation}
  L(\omega) = T_{\mathrm{eff}}(\omega) Z_{\mathrm{mc}}^{\mathrm{ol}}(\omega),
  \label{eq:nyquist-loop-gain}
\end{equation}

where $T_{\mathrm{eff}}(\omega)$ and $Z_{\mathrm{mc}}^{\mathrm{ol}}(\omega)$ are given by Eqs.~\eqref{eq:llrf-effective-feedback} and~\eqref{eq:llrf-main-open-impedance}. Since $L(-\omega)=L^*(\omega)$ and $L(\omega)$ decays rapidly away from $\pm\omega_{\mathrm{rf}}$, it suffices to evaluate stability over a narrow band around $+\omega_{\mathrm{rf}}$.

Under the $\exp(-\mathrm{i}\omega t)$ convention, unstable poles lie in the upper half-plane ($\operatorname{Im}\omega > 0$). We construct a counterclockwise closed Nyquist contour $\Gamma$ enclosing the upper half-plane over this band and indent it into the upper half-plane around the integrator pole of $G_{\mathrm{PI}}(\omega)$ at $\omega=\omega_{\mathrm{rf}}$ so that $\Gamma$ encloses no open-loop poles. By the argument principle, the number of unstable closed-loop poles enclosed by $\Gamma$ equals the winding number of $F(\omega)=1+L(\omega)$ about the origin,
\begin{equation}
  N = \frac{1}{2\pi}\Delta_{\Gamma}\arg F(\omega),
  \label{eq:nyquist-winding}
\end{equation}
or equivalently that of $L(\omega)$ about $-1+\mathrm{i}0$. Provided that the locus of $L(\omega)$ does not pass through $-1+\mathrm{i}0$, the feedback loop is stable if and only if $N=0$. In our numerical implementation, we use adaptive contour refinement and verify that $N$ remains unchanged as the detour radius around $\omega_{\mathrm{rf}}$ is reduced.


\end{document}